\pdfoutput=1
\documentclass{aastex701}

\usepackage{multirow}
\usepackage[utf8]{inputenc}
\usepackage{natbib}
\usepackage{graphicx}
\usepackage{longtable}
\usepackage{enumerate}
\usepackage{amsmath}
\usepackage{hyperref}
\usepackage{CJK}
\usepackage[title]{appendix}
\usepackage{rotating}

\def\msun{\ifmmode {\rm M}_{\mathord\odot}\else $M_{\mathord\odot}$\fi}
\def\rsun{\ifmmode {\rm R}_{\mathord\odot}\else $R_{\mathord\odot}$\fi}
\def\lsun{\ifmmode {\rm L}_{\mathord\odot}\else $L_{\mathord\odot}$\fi}

\def\h2{H$_{2}$}

\def\cm2{cm$^{-2}$}

\DeclareMathOperator{\arcsinh}{arcsinh}

\newcommand{\astrodsb}{Astro-DSB}

\newcommand{\planck}{\textit{Planck}}
\newcommand{\herschel}{\textit{Herschel}}

\newcommand{\hst}{\textit{HST}}
\newcommand{\jwst}{\textit{JWST}}

\newsavebox{\tabmetrics}

\shorttitle{Astro-DSB: Generative Super-Resolution}
\shortauthors{Xu et al.}

\begin{document}
\begin{CJK*}{UTF8}{gbsn}
\title{\astrodsb{}: Physics-Informed Generative Super-Resolution for Astronomical Imaging Surveys}

\author[0000-0001-6216-8931]{Duo Xu}
\affiliation{Canadian Institute for Theoretical Astrophysics, University of Toronto, 60 St. George Street, Toronto, ON M5S 3H8, Canada}
\email[show]{xuduo@cita.utoronto.ca}

\author[0000-0002-1697-3080]{Yilun Guan}
\affiliation{Dunlap Institute for Astronomy \& Astrophysics, University of Toronto, 50 St. George Street, Toronto, ON M5S 3H4, Canada}
\email{yilun.guan@utoronto.ca}

\author[0000-0002-5236-3896]{Peter G. Martin}
\affiliation{Canadian Institute for Theoretical Astrophysics, University of Toronto, 60 St. George Street, Toronto, ON M5S 3H8, Canada}
\email{pgmartin@cita.utoronto.ca}

\author[0000-0003-2573-9832]{Joshua S. Speagle (沈佳士)}
\affiliation{Department of Statistical Sciences, University of Toronto, 9th Floor, Ontario Power Building, 700 University Ave, Toronto, ON M5G 1Z5, Canada}
\affiliation{David A. Dunlap Department of Astronomy \& Astrophysics, University of Toronto, 50 St. George Street, Toronto, ON M5S 3H4, Canada}
\affiliation{Dunlap Institute for Astronomy \& Astrophysics, University of Toronto, 50 St. George Street, Toronto, ON M5S 3H4, Canada}
\affiliation{Data Sciences Institute, University of Toronto, 17th Floor, Ontario Power Building, 700 University Ave, Toronto, ON M5G 1Z5, Canada}
\email{J.speagle@utoronto.ca}

\author[0000-0003-0774-9375]{Ye Zhu}
\affiliation{Laboratoire d'Informatique (LIX), CNRS, \'{E}cole Polytechnique, IPP, France}
\email{ye.zhu@polytechnique.edu}

\begin{abstract}
Mapping cold Galactic dust across wide sky areas is central to star-formation and cosmic microwave background studies, yet all-sky \planck{} observations resolve only ${\sim}5'$ while sharper ground-based surveys filter out large angular scales. We present \astrodsb{}, a generative super-resolution model based on the Diffusion Schr\"{o}dinger Bridge that reconstructs sub-beam emission starting directly from the observed low-resolution map. We train our model exclusively on synthetic dust emission from magnetohydrodynamic molecular-cloud simulations and calibrated turbulence fields, using no real-sky pixels. On unseen simulations exposed to a $100\times$ stronger radiation field, our model recovers $70\%$ of the beam-suppressed power. Applied to \planck{} 217\,GHz and tested against Atacama Cosmology Telescope 220\,GHz observations, our model sharpens the coherent effective beam from $5\farcm50$ to $2\farcm81$. At $95\%$ catalog purity, it recovers $76\%$ more compact sources than \planck{} and $24\%$ more than classical maximum-correlation deconvolution, roughly doubles the recovery of cataloged dust clumps, and conserves source flux outside its reconstructed beam. Across all three dust tests, our reconstructions reproduce multiscale filamentary skewness and kurtosis more accurately than the input maps. Without retraining, the model also sharpens \planck{} 857\,GHz toward \herschel{} 350\,\micron{} by a factor of two and partially recovers fine structure from \hst{} toward \jwst{} in M83. However, coherent gain vanishes on faint background-dominated sky and degrades under heavy noise, a small fraction of detected peaks remain unconfirmed, and bright isolated point sources saturate, and so 
small-scale analyses of our full-sky maps should apply their dust-dominated validity masks.
\end{abstract}


\section{Introduction}
\label{sec:intro}

The cold interstellar medium (ISM), concentrated in giant molecular clouds (GMCs), regulates star formation across galaxies \citep{2004ARA&A..42..211E, 2012A&ARv..20...55H}. Thermal emission from cold dust is also the dominant Galactic foreground to the cosmic microwave background (CMB) above ${\sim}70$\,GHz. At these frequencies it limits component separation, primordial $B$-mode polarization searches, and gravitational lensing reconstructions \citep{2016A&A...594A..10P, 2020A&A...641A...1P}. Both research areas require dust maps that preserve large-scale diffuse emission while resolving small-scale structure.

No single survey provides all-sky coverage, arcminute angular resolution, and sensitivity to large angular scales at the same time. Space observatories such as \planck{} deliver absolutely calibrated all-sky maps \citep{2020A&A...641A...1P}. However, the ${\sim}5'$ beam at 217\,GHz cannot resolve molecular filaments of typical width ${\sim}0.1$\,pc, or ${\sim}2'$ at 150\,pc \citep{2011A&A...529L...6A, 2014prpl.conf...27A}, or sub-arcminute foreground fluctuations \citep{2025JCAP...11..062L}. Ground-based telescopes such as the Atacama Cosmology Telescope (ACT) reach ${\sim}1'$ resolution at 220\,GHz. Yet atmospheric and detector $1/f$ noise \citep{2015ApJ...809...63E} and scan striping \citep{2013ApJ...762...10D} require time-stream high-pass filtering, which removes modes larger than ${\sim}30'$ \citep{2025JCAP...11..061N}. Co-adding \planck{} with ground-based maps restores both scale ranges inside their sky footprint overlap \citep{2025JCAP...11..061N}. Recovering sub-beam structure from \planck{} alone outside ground-based footprints, including much of the Galactic Plane, remains an open problem of interest here.

Deep-learning super-resolution (SR) methods, from convolutional regression networks \citep{2016ITPAM..38..295D} to generative adversarial networks (GANs) \citep{2016arXiv160904802L, 2018arXiv180900219W}, have been applied to galaxy images \citep{2017MNRAS.467L.110S} and radio continuum maps \citep{2022ApJ...939L...4D}. Standard pixel losses cause deterministic regression networks to over-smooth small-scale power in turbulent cascades \citep{2024ApJ...964....2S}, whereas unconstrained GANs can invent sub-beam features that bias the spatial power spectrum $P(k)$ \citep{2023AIES....230015A}. For Galactic foreground modeling, regularized generative networks avoid spectral distortion in a statistical sense. ForSE \citep{2021ApJ...911...42K} uses a GAN to extend the $80'$ \planck{} GNILC dust polarization map deterministically to $12'$, and FORSE+ \citep{2024A&A...686A.290Y} adds stochastic realizations and extends both variants to $3'$. Related GAN studies inpaint masked foregrounds \citep{2020ApJ...905..143P} and translate \planck{} dust and H\,{\sc i} maps into CO emission with cycle-consistency losses \citep{2026A&C....5501070P}. Other frameworks emulate dust intensity with variational autoencoders (VAEs) \citep{2021MNRAS.504.2603T} or synthesize dust polarization with wavelet scattering transforms and phase harmonics \citep{2020A&A...642A.217R, 2021A&A...649L..18R}. Those studies validate generated maps through power spectra, Minkowski functionals, or scattering coefficients, which suits assessing statistically realistic foreground realizations rather than true local sky recovery.

We adopt a diffusion model rather than a GAN or a VAE. GANs generate sharp samples but often miss parts of the target distribution, and VAEs cover the distribution at lower sample sharpness, whereas diffusion models achieve both goals through iterative sampling \citep{2021arXiv211207804X}. Diffusion models optimize a direct regression objective without adversarial training \citep{2020arXiv200611239H} and outperform GANs in image synthesis \citep{2021arXiv210505233D} and SR \citep{2023ITPAM..45.4713S}. In astrophysics they have been applied to galaxy imaging, turbulent random fields, and our earlier inference of GMC volume density \citep{2022MNRAS.511.1808S, 2022arXiv221112444M, 2023ApJ...950..146X}.

Standard Denoising Diffusion Probabilistic Models (DDPMs) \citep{2020arXiv200611239H, 2021arXiv210505233D} initialize their reverse trajectory from pure Gaussian noise. For paired image translation, the Diffusion Schr\"{o}dinger Bridge (DSB) instead learns a stochastic transport directly between paired low- and high-resolution states, fixing the observed map as the initial boundary condition \citep{2021arXiv210601357D, 2023arXiv230205872L, 2023arXiv230316852S}. In our earlier work developing \astrodsb{} for molecular-cloud inversions \citep{Zhu2025AstroDSB}, this paired bridge approach generalized better to out of distribution (OOD) applications than did conditional DDPMs and classical estimators.

Astrophysical applications of survey SR require small-scale emission that lies in the right place on the sky rather than matching field statistics alone. Resolving filaments and dense cores below the \planck{} beam, constraining sub-beam dust foregrounds in CMB component separation \citep{2021ApJ...911...42K, 2024A&A...686A.290Y}, and deblending compact sources all depend on positional fidelity. Therefore, we test our reconstructions not only through power spectra and non-Gaussian statistics but also through mode-by-mode cross-correlations against sharper observations of the same sky. We also benchmark compact-source recovery against classical maximum-correlation deconvolution \citep{1990AJ.....99.1674A} and published submillimeter catalogs. Where no sharper survey exists, we compare our synthetic training distribution directly with real sky tiles to define a spatial validity mask.

\begin{figure*}
  \centering
  \includegraphics[width=\textwidth]{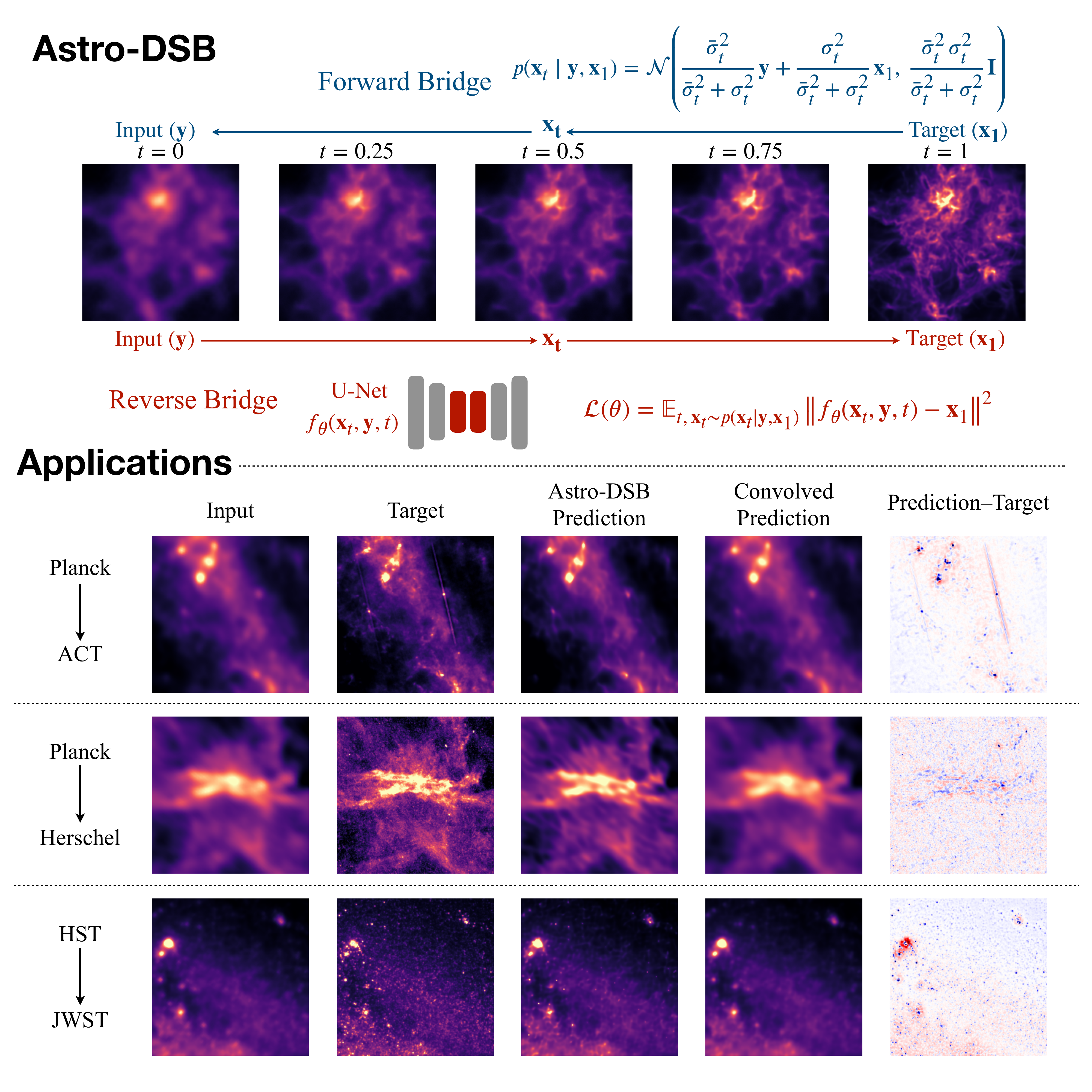}
  \caption{Overview of \astrodsb{}. Top: pairwise bridge between the low-resolution input $\mathbf{y}$ and the high-resolution target $\mathbf{x}_1$ (Section~\ref{sec:methods_dsb}), showing intermediate states $\mathbf{x}_t$ at $t=0,0.25,0.5,0.75,1$. The forward bridge (blue) generates training states, and the reverse bridge (red), parameterized by a U-Net $f_\theta$, reconstructs the target from the input. Bottom: zoomed-in subfields of the three real-sky tests (\planck{} to ACT, \planck{} to \herschel{}, and \hst{} to \jwst{}) in the same orientation as Figures~\ref{fig:comprehensive}--\ref{fig:m83}, showing from left to right the input, target, prediction, prediction convolved to the input beam, and prediction minus target residual. The \herschel{} and \jwst{} subfields lie within the fields of Figures~\ref{fig:spider} and~\ref{fig:m83}. The ACT subfield overlaps the northern edge of the field in Figure~\ref{fig:comprehensive} and extends $1\fdg7$ beyond it. See Section~\ref{sec:methods}.}
  \label{fig:overview}
\end{figure*}

In this paper, we adapt \astrodsb{} to wide-field astronomical survey SR, as illustrated in Figure~\ref{fig:overview}. 
We construct our synthetic training set and assemble our four validation datasets in Section~\ref{sec:data}. 
Section~\ref{sec:methods} formulates the paired diffusion bridge, adaptive normalization, and tiled map-prediction pipeline.
Appendix~\ref{app:config} complements these sections with details of model and training configuration.
In Section~\ref{sec:results_metrics} we define our two-point, non-Gaussian, and compact-source diagnostics. See also Appendix~\ref{app:dvar} for the real-space $\Delta$-variance complement of the angular power spectrum.
We then evaluate reconstruction fidelity across unseen simulations and multi-wavelength sky surveys in Section~\ref{sec:results}.
Appendix~\ref{app:stripe} diagnoses a weak periodic ripple imprinted by the U-Net, which we remove from all released maps, and Appendix~\ref{app:median} shows a held-out I100 patch with median figures of merit.
Section~\ref{sec:discussion} examines resolution limits, noise sensitivity, and real-sky training coverage. 
Section~\ref{sec:release} describes our released all-sky reconstructions.
Finally, we summarize our conclusions in Section~\ref{sec:conclusions}.

\section{Data}
\label{sec:data}

We train \astrodsb{} on synthetic dust emission generated from magnetohydrodynamic (MHD) simulations of GMCs, supplemented by synthetic turbulence fields whose parameter ranges match summary statistics of real cirrus. No real-sky pixels enter training. We combine two radiative-transfer (RT) streams from the same simulation suite, an analytic modified-blackbody continuum (Section~\ref{sec:data_synth}) and multi-band Monte Carlo dust emission from \textsc{SKIRT} (Section~\ref{sec:data_skirt}). A single degradation pipeline converts both streams into paired training patches and injects sky contaminants and instrumental systematics (Section~\ref{sec:data_pipeline}), reserving all observational maps for testing (Section~\ref{sec:data_test}).

\subsection{Simulation suite and clean dust continuum}
\label{sec:data_synth}

Both synthetic data streams are built on the same suite of MHD simulations of GMCs from the \textsc{Starforge} project \citep{2021MNRAS.506.2199G, 2022MNRAS.512..216G}, run with the \textsc{Gizmo} code. The suite spans a multi-dimensional initial-condition parameter space, varying the magnetic field strength, the virial parameter, the turbulence initialization, and the evolutionary stage. In total, the suite comprises 14 distinct initial conditions. Of these, 12 are used for training, contributing 379 simulation snapshots at different evolutionary stages. The remaining 2 initial conditions, the I100 runs in which the interstellar radiation field (ISRF) is $100\times$ the Milky Way fiducial value, are reserved for OOD testing and validation, providing 40 independent snapshots. The I100 runs produce morphologically more extreme structures than the training set, providing a stringent test of generalization.

Synthetic dust continuum maps at $850\,\mu$m (353\,GHz) are generated by projecting particle emission along 20 viewing directions per snapshot that form a Fibonacci lattice on one hemisphere. Their inclinations are spaced uniformly in $\cos i$ from $0\degr$ to $90\degr$, and successive azimuths advance by the golden angle, so that the directions trace a spiral from the pole to the equator. For optically thin emission the opposite hemisphere only adds mirror images, which the random flips of Section~\ref{sec:data_pipeline} already supply.
The specific intensity contributed by each simulation particle is computed from the optically thin modified blackbody
\begin{equation}
I_\nu = \kappa_{850}\,\Sigma_{\mathrm{dust}}\,B_\nu(T_{\mathrm{dust}}),
\label{eq:dust_emission}
\end{equation}
where $\kappa_{850} = 1.2$\,cm$^2$\,g$^{-1}$ is our adopted dust mass opacity at $850\,\mu$m, $\Sigma_{\mathrm{dust}}$ is the projected dust surface density assuming a dust-to-gas mass ratio of $0.01$, and $B_\nu(T_{\mathrm{dust}})$ is the Planck function evaluated at the dust temperature of each gas particle, which we take from the \textsc{Starforge} snapshot. \textsc{Starforge} sets this temperature by grain absorption--emission equilibrium with the radiation field evolved by its multi-band radiative transfer \citep{2021MNRAS.506.2199G}.
Particle luminosities are binned onto a $2048\times2048$\,px grid across a 20\,pc field of view and divided by the pixel solid angle to yield surface brightness. Each map is then convolved with a 1-pixel Gaussian kernel to smooth discrete particles before conversion to MJy\,sr$^{-1}$. At $850\,\mu$m the dust is optically thin, and so the emission traces cold-dust column density weighted by dust temperature, non-linearly through $B_\nu(T_{\mathrm{dust}})$. Its morphology varies little across millimeter and submillimeter bands, including the \herschel{} SPIRE 350\,\micron{} band evaluated in Section~\ref{sec:data_herschel}. Because this emission is evaluated analytically rather than by Monte Carlo photon transport, the maps are free of Poisson photon noise. Since all maps are normalized before training via the asymmetric arcsinh scheme (Section~\ref{sec:methods_norm}), the model is insensitive to the absolute flux calibration or pre-factors in Equation~\ref{eq:dust_emission}.

\subsection{Multi-band dust emission: \textsc{SKIRT} radiative transfer}
\label{sec:data_skirt}

Optically thin thermal dust emission applies to millimeter and submillimeter wavelengths. Near-infrared observations such as our \hst{}-to-\jwst{} test also include dust scattering, local optical depth, and non-equilibrium heating of small grains. To include these morphologies in training, we generate a second synthetic stream using the three-dimensional Monte Carlo radiative-transfer code \textsc{SKIRT}~9 \citep{2020A&C....3100381C}. For each \textsc{Starforge} snapshot from Section~\ref{sec:data_synth}, protostellar sink particles act as internal radiation sources alongside an external ISRF. Each sink particle receives a spectral energy distribution from the young-stellar-object grid of \citet{2007ApJS..169..328R}, matched in radius and effective temperature and scaled to the sink luminosity, with a blackbody spectrum for hotter stars. The external radiation field follows \citet{1983A&A...128..212M} at unit strength for the 12 training runs and at $100\times$ for the 2 held-out I100 runs. \textsc{SKIRT} propagates this radiation through the THEMIS dust model \citep{2024A&A...684A..34Y}, a mixture of amorphous silicate and hydrocarbon grains at a dust-to-gas mass ratio of 0.01. It computes absorption, anisotropic Henyey--Greenstein scattering, and stochastic thermal re-emission on an adaptive octree grid. Holding out the two I100 runs ensures that neither synthetic stream exposes the model to I100 morphologies during training.

We image each snapshot along the same 20 directions over a 24\,pc field of view on a $1536\times1536$\,px grid at an assumed distance of 140\,pc, using $4.5\times10^{9}$ photon packets per realization. Where the near-infrared bands are optically thick, views from the opposite hemisphere would differ, and so these directions sample only half of the possible near-infrared views. We co-add multiple random-seed realizations with photon weighting and apply a $3\times3$ median filter to suppress isolated Monte Carlo spikes without broadening the point-spread function (PSF). From each gallery spanning the full \textsc{SKIRT} frequency coverage we retain, for training, five broad bands spanning $1.1$ to $250\,\micron$, namely \hst{}/WFC3 F110W at $1.1\,\micron$, \textit{Spitzer}/IRAC $4.5\,\micron$, \textit{Spitzer}/MIPS $24$ and $70\,\micron$, and \herschel{}/SPIRE $250\,\micron$ \citep{2010A&A...518L...3G}. These bands progress from the effects of scattered starlight and extinction in the near-infrared, through stochastically heated small-grain emission at $24\,\micron$, to large-grain thermal emission at $70$ and $250\,\micron$. Each training draw selects a single band at a single viewing angle at random, and so our model learns from an unlabeled library of multi-wavelength dust textures that retain residual Monte Carlo photon noise. These thermal bands are not redundant with the analytic $850\,\mu$m stream. At $70$ and $250\,\micron$ the emission depends far more steeply on dust temperature than at $850\,\mu$m, and \textsc{SKIRT} computes grain temperatures from its own radiation field, with stochastic heating that reduces to equilibrium for large grains, rather than adopting the \textsc{Starforge} temperatures.

\subsection{Training-data preparation}
\label{sec:data_pipeline}

A single on-the-fly pipeline converts both synthetic streams into paired $256\times256$\,px low- and high-resolution maps, with all rates, realized fractions, and parameter ranges tabulated in Appendix~\ref{app:config}. Each training item selects the clean-continuum stream or the \textsc{SKIRT} stream with equal $50\%$ probability and extracts eight patches. Every augmentation below is drawn as an independent per-patch Bernoulli trial at each training step. Because several branches apply only to eligible subsets of patches, Appendix~\ref{app:config} reports both the Bernoulli probability among eligible patches and the overall realized fraction across all training patches, which equals that probability times the eligible fraction. For example, the Gaussian CMB component is drawn at Bernoulli rate $0.9$ outside the $15\%$ clean regime, appearing in $77\%$ of all training patches.

Each patch starts as a random crop of $512$--$1536$\,px of a simulation image, resampled onto a working grid of at most $768\times768$\,px where sky additions and beam convolutions are applied before final resampling onto the $256\times256$\,px output grid. These crops span $5$--$15$\,pc of the 20\,pc continuum maps and $8$--$24$\,pc of the 24\,pc \textsc{SKIRT} maps. Adopting a reference pixel scale of $0\farcm5$\,px$^{-1}$, or $128'$ across a patch, places them at effective cloud distances of $134$--$403$\,pc and $215$--$645$\,pc, or ${\sim}130$--$650$\,pc for both streams together.

Every \textsc{Starforge} snapshot contains dense self-gravitating filaments, whereas much of the real sky is diffuse cirrus. To cover non-self-gravitating emission, $35\%$ of training patches invoke a synthetic turbulence generator. We draw an anisotropic two-dimensional Gaussian random field with power spectrum $P(k) = (k^2 + k_{\rm inj}^2)^{-\gamma/2}$ and spectral index $\gamma \in [2.9, 3.6]$. We then standardize it on the working grid and exponentiate it into a unit-mean log-normal column density of logarithmic width $\sigma = \frac{1}{2}[\ln(1 + b^2\mathcal{M}^2)]^{1/2}$, using sonic Mach numbers $\mathcal{M} \in [0.7, 2.2]$ and forcing parameters $b \in [0.3, 0.6]$. Nearly half of these fields are multiplied by one to three broad curved ridges, and each synthetic turbulence realization either replaces the simulation crop in $65\%$ of such draws or adds to an attenuated copy of it (Appendix~\ref{app:config}). We chose these parameter intervals to match the power-spectrum slope, log-normal width, bright-pixel fraction, and anisotropy of eight \herschel{} 350\,\micron{} maps of the Polaris Flare cirrus. While this generator does rely on real-sky summary statistics, no Polaris pixels enter training, and Polaris is not among our test fields.

Before applying instrumental beams, we add sky components shared by both the input and the target so that the network learns to preserve astrophysical backgrounds while sharpening dust morphology (Appendix~\ref{app:config}). Most patches receive an exponentiated fractal Galactic cirrus background with $P(k)\propto k^{-2.7}$ and a cosmic infrared background (CIB) confusion field of unresolved point sources, while roughly half receive magnetically aligned striations. Outside the clean regime below, most patches also receive a faint Gaussian CMB realization. Clean-continuum patches additionally receive bright compact point sources in nearly half of draws to match the protostellar peaks present in \textsc{SKIRT}. Smaller fractions of non-generator patches are scaled to near-vacuum, attenuated, or multiplied by a smooth mask that breaks filaments into isolated clumps.

To form the high-resolution target, we smooth the working-grid map with a narrow Gaussian beam of FWHM $0.4$--$3.5$ output pixels, corresponding to $0\farcm2$--$1\farcm75$ at $0\farcm5$\,px$^{-1}$, and resample onto $256\times256$\,px. Turbulence patches use a slightly narrower target beam (Appendix~\ref{app:config}). To form the low-resolution input, we smooth with a beam $3$--$6\times$ broader and downsample onto a $51\times51$\,px coarse grid. We inject instrumental noise on that coarse grid and upsample back to $256\times256$\,px using randomly chosen bicubic or bilinear interpolation. Instrumental noise affects the input alone across three regimes detailed in Appendix~\ref{app:config}. A clean regime covering $15\%$ of patches omits CMB, scanning stripes, and post-upsampling noise while adding little or no white noise, as in high signal-to-noise imaging from space telescopes. Low-noise and ordinary-noise regimes covering $21\%$ and $64\%$ of patches add progressively stronger coarse-grid white noise relative to the coarse-map standard deviation $\sigma_c$. Outside the clean regime, half of eligible patches, or $42.5\%$ overall, independently receive signal-correlated shot noise. At the same rate, $20\%$--$60\%$ of the white-noise variance is replaced by an isotropic red Gaussian field with power proportional to $1 + (\ell_{\rm knee}/\ell)^3$ for $\ell_{\rm knee} \in [800, 1200]$. Independently at the same rate, we add row-constant scanning stripes on the $51\times51$ grid, drawn from a one-dimensional Gaussian sequence with power $\propto f^{-1}$ over $1/51$ to $0.5$ cycles per coarse pixel. Stripe amplitudes are scaled to $0.1$--$0.3\,\sigma_c$ in the ordinary-noise regime and $0.005$--$0.03\,\sigma_c$ in the low-noise regime.

These map-domain noise terms are phenomenological augmentations rather than an instrument simulator. True $1/f$ noise originates in time-ordered detector streams and projects onto the sky through the scan strategy and map-maker, which cannot be reproduced solely in map space. Adding axis-aligned stripes and red noise to the coarse input instead trains the network not to amplify destriping residuals and large-scale noise in low-resolution survey maps such as \planck{} \citep{2020A&A...641A...3P}. High-resolution ACT and \herschel{} maps are never passed to the network. Their instrumental noise enters only through the evaluation references, where independent additive noise lowers the measured coherence $C(k)$, coherent transfer $\beta(k)$, and band-power recovery $F$ relative to a noiseless sky (Section~\ref{sec:metric_beta}).

After upsampling to $256\times256$\,px, noisy-regime inputs receive weak high-frequency white noise and, in half of patches, a random sub-pixel shift within $\pm0.5$\,px so that the network cannot invert a fixed interpolation kernel. Input and target are then jointly flipped and, in half of patches, rotated by a random angle in $[0\degr, 360\degr]$ with input-median padding, randomizing stripe orientations across the sky (Appendix~\ref{app:config}). Finally, both maps are normalized using bounds derived from the input (Section~\ref{sec:methods_norm}), and the normalized target is clipped to $[0,1]$. 

The held-out I100 evaluation and the validation preparations use the same pipeline without sky contaminants, stripes, or red noise. They use centered crops, bicubic interpolation, $2\%$ white noise, and fixed beams of $1\farcm5$ for the truth and $7\farcm5$ for the input, with $20\%$ of loader slots hashed to synthetic turbulence fields (Section~\ref{sec:results_ood}).

\subsection{Observational test data}
\label{sec:data_test}

The held-out I100 simulation (Section~\ref{sec:data_synth}) probes out-of-distribution generalization, and the three real-sky low- and high-resolution image pairs described below span the matched-frequency, cross-instrument, and cross-domain regimes. Together they form the four progressively harder zero-shot generalization tests of the utility of the reverse bridge of our trained model, as evaluated in Section~\ref{sec:results}.

\subsubsection{\planck{} 217\,GHz and ACT DR6 220\,GHz}
\label{sec:data_test_act}

Our primary real-sky benchmark takes as its ${\sim}5'$ low-resolution input the \planck{} 2013 nominal-mission 217\,GHz map with zodiacal emission removed \citep{2014A&A...571A...8P, 2014A&A...571A..14P}, bilinearly reprojected onto the $0\farcm5$ equatorial plate carr\'{e}e (CAR) grid of ACT. We evaluate our reconstruction against the ACT\,DR6 220\,GHz night-only co-added map \citep{2025JCAP...11..061N} at ${\sim}1'$ resolution. This co-add combines ACT with \planck{} data, which dominate its large angular scales \citep{2020JCAP...12..046N}. Zodiacal emission is faint at 217\,GHz and smooth on degree scales \citep{2014A&A...571A..14P}, and so whether it was removed from those \planck{} data has a negligible effect on our arcminute-scale comparison. Whereas the \planck{} input preserves large-scale diffuse emission, the ACT reference contains detector noise, scan-synchronous stripes, and atmospheric high-pass filtering above ${\sim}30'$. Because no real-sky pixels enter training, the entire ACT footprint is held out from training. The statistical precision of our ACT metrics is set by the number of independent Fourier modes per angular band rather than by the raw pixel count. We measure all ACT figures of merit on a contiguous $2048\times2048$\,px validation region spanning ${\approx}17\degr\times17\degr$ (Section~\ref{sec:results_act}), centered near the Galactic Center at $\alpha = 265\fdg31$, $\delta = -30\fdg00$ ($\ell = 358\fdg6$, $b = 0\fdg3$). This field spans intense inner-plane dust complexes, fainter cirrus away from the plane, and the western boundary of the ACT survey, covering $173.0$\,deg$^2$ of valid ACT sky once $\cos\delta$ solid-angle weighting and footprint gaps are accounted for. Because aggregate figures of merit over this region weight its bright inner-plane emission heavily, Section~\ref{sec:discussion_simreal} also evaluates $\eta$ and $\beta(5')$ tile by tile across all $1{,}782$ valid $90'\times90'$ tiles of the ACT validation split, including $1{,}543$ faint tiles below $300\,\mu$K$_{\rm CMB}$. Complementing that tile-level check, the Spider-1 benchmark below tests intermediate-latitude cirrus far from the plane at $b \approx +41\degr$.

\subsubsection{\planck{} 857\,GHz and \herschel{}/SPIRE 350\,\micron{} imaging of Spider-1}
\label{sec:data_herschel}

To test transfer between two space observatories at a higher dust-continuum frequency, we pair the \planck{} 2018 full-mission 857\,GHz map \citep{2020A&A...641A...1P, 2020A&A...641A...3P} at its ${\sim}4\farcm6$ effective beam with archival \herschel{} Space Observatory \citep{2010A&A...518L...1P} SPIRE \citep{2010A&A...518L...3G} 350\,\micron{} observations at ${\sim}25''$ effective beam. In this case the reference field is the intermediate-latitude cirrus field Spider-1 \citep{2023ApJ...948....4Z, 2025A&A...704A.269L} centered at $\alpha = 10^{\rm h}37^{\rm m}57^{\rm s}$, $\delta = +72\degr59'41''$, near $\ell \approx 135\degr$ and $b \approx +41\degr$ from \herschel{} observation ID~1342231360. Both bands are centered near 350\,\micron{}, isolating the test to instrumental resolution transfer without cross-frequency spectral extrapolation. We bin the \herschel{} reference map by $2\times$ onto $20''$ gnomonic (local TAN) pixels without extra smoothing. Each $1\farcm7$ \textsc{HEALPix} pixel of \planck{} then spans ${\approx}5$ working pixels, close to the fivefold ratio between the coarse input grid and the output grid in training (Section~\ref{sec:data_pipeline}), although the ${\sim}11\times$ beam ratio still exceeds our trained $3$--$6\times$ range. We bilinearly sample \planck{} 857\,GHz onto the same grid, covering $21.1$\,deg$^2$ of valid \herschel{} sky, and apply the \astrodsb{} reverse bridge directly using this low-resolution input without retraining or fine-tuning. Our 217\,GHz input instead comes from the 2013 nominal-mission release (Section~\ref{sec:data_test_act}). Over Spider-1 the 2013 and 2018 857\,GHz maps differ by a $3.5\%$ gain and a constant offset to within $1.6\%$ of the map rms, and our normalization (Section~\ref{sec:methods_norm}) leaves the network input unchanged under any positive gain and offset.

\subsubsection{HST and JWST near-infrared imaging of M83}
\label{sec:data_m83}

Our most demanding test is cross domain. We apply \astrodsb{} to near-infrared imaging of the spiral galaxy M83, shifting simultaneously to optical-infrared space telescopes and an extragalactic star-forming disk. The input is the \hst{} WFC3/IR F160W drizzled image at $1.54\,\micron$ with a ${\sim}0\farcs20$ PSF on $0\farcs09$ pixels from Early Release Science program GO~11360, Hubble Legacy Archive product \texttt{hst\_11360\_61\_wfc3\_ir\_f160w\_drz}. The reference is the \jwst{} NIRCam F150W level-3 mosaic at $1.50\,\micron$ with a ${\sim}0\farcs07$ PSF on $0\farcs0312$ pixels from JWST-FEAST program GO~1783, product \texttt{jw01783-o001\_t001\_nircam\_clear-f150w\_i2d}. Both datasets were retrieved from MAST in 2026 June and archived under \dataset[doi:10.17909/bmvy-yy28]{https://doi.org/10.17909/bmvy-yy28}, with the \hst{} image reprojected onto the \jwst{} pixel grid over the nuclear and inner-arm region. Because the Hubble Legacy Archive astrometry predates \textit{Gaia} alignment, it is offset by $0\farcs43$, or $13.8$ \jwst{} pixels, from the \jwst{} mosaic. Keeping the \hst{} input fixed, we remove this offset by shifting the \jwst{} map by the amount that maximizes the cross-correlation of high-pass-filtered images, and we trim the borders to a common $30\farcs5\times30\farcs5$ field of $976\times976$\,px. We run \astrodsb{} on the \hst{} map resampled onto the \jwst{} grid and onto grids two and three times as fine, downsampling each output back onto the \jwst{} grid for evaluation. On the native \jwst{} grid each $0\farcs09$ \hst{} pixel spans only $2.9$ pixels, whereas on the twofold grid it spans $5.8$ working pixels, close to the fivefold coarse-to-output grid ratio used in training (Section~\ref{sec:data_pipeline}). We therefore adopt the twofold grid, which also yields the highest recovery against \jwst{}, and report all three grids in Section~\ref{sec:results_m83}. Per-patch normalization (Section~\ref{sec:methods_norm}) makes this evaluation invariant to the unit difference between \hst{} in electrons\,s$^{-1}$ and \jwst{} in MJy\,sr$^{-1}$.

\section{Methods}
\label{sec:methods}

We aim to reconstruct a high-resolution map $\mathbf{x}_1$ from a low-resolution observation $\mathbf{y}$ (Figure~\ref{fig:overview}). Sub-beam modes attenuated by the instrument beam and noise admit multiple fine-scale realizations, and so we formulate SR as stochastic transport while noting that the spread across posterior draws is not a calibrated error bar (Section~\ref{sec:results_reproducibility}). Our model builds on the \astrodsb{} framework developed for GMC physical parameter inversions \citep{Zhu2025AstroDSB}. We retain its pairwise bridge and two-channel input conditioning without bridge-endpoint noise perturbation. For wide-field imaging surveys, we add an adaptive asymmetric arcsinh normalization (Section~\ref{sec:methods_norm}) and a Hann-windowed sliding-tile pipeline (Section~\ref{sec:methods_infer}).

\subsection{DSB framework for astrophysical SR}
\label{sec:methods_dsb}

We adopt the tractable pairwise bridge formulation of \citet{Zhu2025AstroDSB}, which builds on the Diffusion Schr\"{o}dinger Bridge \citep{2021arXiv210601357D, 2023arXiv230316852S} and the image-to-image Schr\"{o}dinger bridge (I$^2$SB) \citep{2023arXiv230205872L}. During training, all bridge variables $(\mathbf{y}, \mathbf{x}_t, \tilde{\mathbf{x}}_1)$ are synthetic pairs transformed into the normalized $[0,1]$ space of Section~\ref{sec:methods_norm}.

For a paired normalized input $\mathbf{y}$ and target $\tilde{\mathbf{x}}_1$ on the same $256\times256$\,px grid, the forward bridge defines a closed-form Gaussian transition for the intermediate state $\mathbf{x}_t$ at diffusion time $t\in[0,1]$,
\begin{equation}
  p(\mathbf{x}_t \mid \mathbf{y},\,\tilde{\mathbf{x}}_1) =
    \mathcal{N}\!\left(
      \frac{\bar{\sigma}_t^2}{\bar{\sigma}_t^2 + \sigma_t^2}\,\mathbf{y}
      + \frac{\sigma_t^2}{\bar{\sigma}_t^2 + \sigma_t^2}\,\tilde{\mathbf{x}}_1,\;
      \frac{\bar{\sigma}_t^2\,\sigma_t^2}{\bar{\sigma}_t^2 + \sigma_t^2}\,\mathbf{I}
    \right).
  \label{eq:forward_bridge}
\end{equation}
Here $\sigma_t^2 = \int_0^t \xi_\tau\,d\tau$ and $\bar{\sigma}_t^2 = \int_t^1 \xi_\tau\,d\tau$ are accumulated forward and reverse variances, and $\mathbf{I}$ is the identity matrix. We use a linear noise schedule $\{\xi_t\}$ with $\xi_{\max}=0.02$ across $T=1000$ steps. The bridge endpoints are fixed at $\mathbf{x}_0=\mathbf{y}$ and $\mathbf{x}_1=\tilde{\mathbf{x}}_1$, and so every intermediate state interpolates between the observed low-resolution map and the high-resolution target plus scheduled Gaussian noise.

\citet{Zhu2025AstroDSB} optionally perturbed the bridge starting point to $\mathbf{y} - \boldsymbol{\varepsilon}$ with $\boldsymbol{\varepsilon} \sim \lambda\mathcal{N}(\mathbf{0},\mathbf{I})$ to absorb observational noise. In our SR model we set $\lambda = 0$, starting both training and prediction directly from $\mathbf{x}_0 = \mathbf{y}$ and handling observational noise through the physical-space input augmentations of Section~\ref{sec:data_pipeline}. Throughout the reverse trajectory, we concatenate the normalized input $\mathbf{y}$ with the current state $\mathbf{x}_t$ as a two-channel input to the neural network $f_\theta$ at every step $t$, reinforcing consistency with the observed map \citep{Zhu2025AstroDSB}.

The training objective is the direct prediction loss in normalized space,
\begin{equation}
  \mathcal{L}(\theta) =
    \mathbb{E}_{t,\,\mathbf{x}_t \sim p(\mathbf{x}_t \mid \mathbf{y},\,\tilde{\mathbf{x}}_1)}
    \left\|
      f_\theta(\mathbf{x}_t,\,\mathbf{y},\,t) - \tilde{\mathbf{x}}_1
    \right\|^2,
  \label{eq:loss}
\end{equation}
where $\mathbf{x}_t$ is sampled from Equation~\ref{eq:forward_bridge}, $\tilde{\mathbf{x}}_1 \in [0,1]$ is the asymmetric arcsinh normalized target, and $f_\theta$ directly predicts the clean normalized output at each diffusion step.

When predicting on a new map, the reverse bridge is integrated from $\mathbf{x}_0 = \mathbf{y}$ using the DDPM sampler \citep{2020arXiv200611239H} with DDIM-style step skipping \citep{2020arXiv201002502S} at the step counts specified in Section~\ref{sec:methods_infer}. At each step, $f_\theta$ predicts $\hat{\mathbf{x}}_1 \in [0,1]$ directly, which updates the bridge state via the reverse transition to yield the final normalized reconstruction.

\subsection{Network architecture}
\label{sec:methods_arch}

Our prediction network $f_\theta$ adopts the U-Net architecture of the ablated diffusion model (ADM) \citep{2021arXiv210505233D}, with complete layer specifications and hyperparameter values listed in Appendix~\ref{app:config}. It maps the stacked two-channel $256\times256$\,px tensor $[\mathbf{x}_t;\,\mathbf{y}]$ and sinusoidal timestep embedding to a single-channel reconstruction through multi-scale residual blocks, intermediate self-attention layers, and adaptive group normalization. A lightweight convolutional projection head terminates in a sigmoid activation that bounds predictions to $\hat{\mathbf{x}}_1 \in [0,1]$. During training we maintain an exponential moving average (EMA) of the network weights alongside the raw network weights (Section~\ref{sec:methods_infer}).

\subsection{Adaptive asymmetric arcsinh normalization}
\label{sec:methods_norm}

Millimeter and infrared sky maps span several decades in intensity, from faint CMB fluctuations of a few $\mu$K to bright Galactic cores above $10^4\,\mu$K, and mean-subtracted maps contain negative pixels. Linear scaling compresses faint diffuse structure, logarithmic scaling fails at non-positive values, and a fixed arcsinh scale cannot adapt across both quiet cirrus and star-forming ridges. We therefore introduce adaptive asymmetric arcsinh (AAA) normalization.

Given a raw patch $x$, after subtracting its pixel median $x_{\mathrm{med}}$ when predicting on survey data, the normalized value is
\begin{equation}
  \tilde{x} = \frac{\arcsinh(x/\alpha) - u_{\min}}{u_{\max} - u_{\min}},
  \label{eq:arcsinh}
\end{equation}
where $\alpha = 3\,\sigma_x$ sets the adaptive transition scale from the patch standard deviation $\sigma_x$, floored at $2\%$ of $\max|x|$ during training. The bounds are set by
\begin{equation}
\begin{split}
  p_{\max} &= 2.5 \times
    \min\!\left[\max\!\left(x_{99.9\%},\;+10\sigma_x\right),\;x_{\max}\right], \\[4pt]
  p_{\min} &= 2.5 \times
    \max\!\left[\min\!\left(x_{0.1\%},\;-10\sigma_x\right),\;x_{\min}\right],
\end{split}
\label{eq:smart_bounds}
\end{equation}
with $u_{\min} = \arcsinh(p_{\min}/\alpha)$ and $u_{\max} = \arcsinh(p_{\max}/\alpha)$. Combining 0.1th and 99.9th percentiles with $\pm10\sigma_x$ limits accommodates point sources while rejecting single-pixel glitches. The $2.5\times$ headroom factor reserves dynamic range above the smooth input for sharpened sub-beam peaks and valleys. We set it to the ratio of the nominal $5\times$ training-grid refinement (Section~\ref{sec:data_pipeline}) to the ${\approx}2\times$ coherent resolution gain on ACT (Section~\ref{sec:results_posterior}). Smoothing lowers the peak of an unresolved source by $(\theta_{\rm in}/\theta_{\rm out})^2$, a factor of 9--36 across our trained beam ratios, but lowers extended-emission peaks far less. On the 266 held-out I100 pairs (Section~\ref{sec:results_ood}), where $(\theta_{\rm in}/\theta_{\rm out})^2 = 25$, the $1\farcm5$ target peaks exceed the $7\farcm5$ input peaks by a median factor of $2.5$ and at most $3.1$. Consequently, this headroom clips only $0.06\%$ of target pixels on average and $0.6\%$ at the 99th percentile. From $(\alpha, u_{\min}, u_{\max})$ computed on the input patch, physical intensities are recovered via
\begin{equation}
  x = \alpha\,\sinh\!\left[\tilde{x}(u_{\max} - u_{\min}) + u_{\min}\right] + x_{\mathrm{med}}.
  \label{eq:inverse_arcsinh}
\end{equation}
During training, both $\mathbf{y}$ and $\mathbf{x}_1$ are transformed with the input patch's $(\alpha, u_{\min}, u_{\max})$ at $x_{\mathrm{med}}=0$, and $\tilde{\mathbf{x}}_1$ is clipped to $[0,1]$. Any target peak exceeding $2.5\times$ the input bound therefore saturates at unity, which caps the recovered flux of bright isolated point sources (Section~\ref{sec:results_sources}).

\subsection{Map prediction and sliding-window Hann blending}
\label{sec:methods_infer}

To reconstruct every field wider than one patch, which includes all of our real-sky tests, we partition the input map into overlapping $256\times256$\,px tiles stepped by a stride of $128$\,px, applying reflection padding along the bottom and right borders of the wide input map. Each tile has its median subtracted, is normalized by Equation~\ref{eq:arcsinh}, is integrated through the reverse bridge, and is inverted back to physical units via Equation~\ref{eq:inverse_arcsinh}. Our single-realization real-sky maps (Sections~\ref{sec:results_act}--\ref{sec:results_m83}) and released all-sky products use 20 network evaluations per tile with the raw network weights. The held-out I100 evaluation and the 12-draw ACT ensemble (Section~\ref{sec:results_posterior}) instead use 100 evaluations and the EMA weights (Appendix~\ref{app:config}), and Section~\ref{sec:results_reproducibility} verifies that varying the evaluation count between 10 and 100 leaves coherent beam-scale recovery unchanged. This difference arose from separate prediction scripts for wide maps and for held-out evaluation, and we did not regenerate the released maps with the evaluation setting. On the ACT validation region, the single-realization map reaches $\beta(5') = 0.33$, $F = 0.12$, and $\eta = 1.09$, at or below the low end of the 12 ensemble draws, which span $0.32$--$0.46$, $0.12$--$0.18$, and $1.13$--$1.34$. The real-sky figures of merit we report are therefore conservative.

Overlapping patches are blended using a 2D Hann window $w(i,j) = w_{\rm 1D}(i)\times w_{\rm 1D}(j)$ with $w_{\rm 1D}(n) = \sin^2\!\left(\pi n/(N-1)\right)$ for $0 \le n \le N-1$ and $N = 256$. The final map is
\begin{equation}
  \hat{x}_1(i,j) = \frac{\displaystyle\sum_p\, \hat{x}_1^{(p)}\,w^{(p)}(i,j)}
                        {\displaystyle\sum_p\, w^{(p)}(i,j)},
  \label{eq:hann}
\end{equation}
where the sum runs over all patches $p$ overlapping pixel $(i,j)$. The Hann weighting downweights patch boundaries and upweights patch centers, producing seamless transitions across the tiled output. Reflection padding is trimmed after blending to restore the original map dimensions.

\subsection{Training details}
\label{sec:methods_training}

We trained \astrodsb{} on four NVIDIA H100 GPUs with Distributed Data Parallel and AdamW \citep{2017arXiv171105101L} on a cosine learning-rate schedule, using bfloat16 mixed precision, an effective batch size of 64 patches, and gradient clipping (Appendix~\ref{app:config}). All sky and noise augmentations in Section~\ref{sec:data_pipeline} were redrawn on the fly in physical units at every step.

To save compute while developing the data generator, we obtained our final trained model across a base stage and two warm-started stages, each restoring the weights, optimizer, and schedule of the preceding run (Appendix~\ref{app:config}), for a total of $9101$ epochs. The base stage trained from scratch on clean continuum maps before introducing a continuum/\textsc{SKIRT} mix, the second stage added the synthetic turbulence generator, and the final stage trained under the full configuration of Section~\ref{sec:data_pipeline}.

Warm-starting was a practical shortcut rather than a recommended recipe, and users retraining our architecture should train from scratch with the final configuration. In standard supervised classification, warm-started networks can generalize slightly worse than fresh runs \citep{2019arXiv191008475A}. Conversely, in diffusion models, distinct training runs and even networks trained on disjoint subsets converge to nearly identical score functions once data coverage is sufficient \citep{2023arXiv231002557K, 2023arXiv231005264Z}. We have not trained an equivalent model from scratch to quantify any difference directly.

\section{Evaluation metrics}
\label{sec:results_metrics}

We evaluate reconstructions across spectral amplitude, spatial phase coherence, non-Gaussian morphology, and compact-source recovery. Standard computer-vision metrics such as Peak Signal-to-Noise Ratio (PSNR) and Structural Similarity Index Measure (SSIM) \citep{Wang2004SSIM} penalize suppression of reference-map scan stripes and need not reflect accuracy in the spatial power spectrum required for ISM and CMB science \citep{2023AIES....230015A, 2024ApJ...964....2S}.

\subsection{Angular power spectrum $P(k)$}
\label{sec:metric_pk}

The azimuthally averaged power spectrum $P(k)=\langle|\tilde{I}(\mathbf{k})|^2\rangle_{|\mathbf{k}|=k}$ measures variance as a function of spatial wavenumber $k = 1/\theta$, following an approximate power law $P(k)\propto k^{-\gamma}$ in the inertial range of interstellar turbulence \citep{2004ARA&A..42..211E}. Because discrete Fourier transforms assume periodic boundaries, mismatches between opposite edges of a non-periodic sky cut create a boundary discontinuity that leaks spurious power $\propto k^{-2}$ across high-$k$ bins and biases $P(k)$ and $C(k)$ (Equation~\ref{eq:coherence}) at sub-beam scales. Multiplying the field by a Hann or Tukey window suppresses this jump at the cost of down-weighting outer map regions. Instead, we subtract the mean of valid pixels and taper internal mask holes with a $\sigma=15$\,px Gaussian-smoothed validity mask, which equals unity across unmasked maps. We then extend each 2D map to $2H\times2W$ by mirror reflection across both axes before taking the Fourier transform, binning Fourier modes at the original wavenumber spacing to avoid boundary jumps at full pixel weight.

In our diagnostic figures we compare $P(k)$ of the reconstruction against the ground-truth reference map convolved to the input beam and against a shaded reference band. Each band is formed by convolving the reference map with two Gaussian kernels $\theta_{\rm k}$ chosen visually to bracket the reconstructed spectrum at intermediate scales. Combining $\theta_{\rm k}$ in quadrature with the reference beam $\theta_{\rm ref}$ gives the effective resolution bounds $(\theta_{\rm ref}^2 + \theta_{\rm k}^2)^{1/2}$ used in each figure, in Appendix~\ref{app:dvar}, and for the resolution-matched references in Section~\ref{sec:metric_nongauss}. Because these kernels serve as visual guides rather than fitted parameters, Sections~\ref{sec:results_ood}--\ref{sec:results_m83} report the exact fraction of wavenumber bins inside each band alongside an automated $95\%$-bin bracketing check.

From the power spectrum we define the band-power recovery fraction
\begin{equation}
    F = \frac{\int_{k_{\rm beam}}^{k_{\rm Nyq}}
    [P_{\rm DSB} - P_{\rm input}]\,dk}
    {\int_{k_{\rm beam}}^{k_{\rm Nyq}}
    [P_{\rm true} - P_{\rm input}]\,dk},
    \label{eq:F}
\end{equation}
integrated from the input beam wavenumber $k_{\rm beam}=1/\theta_{\rm beam}$ to Nyquist $k_{\rm Nyq}$. Here $F=1$ indicates full restoration of the beam-attenuated band power, $F<1$ partial restoration, and $F>1$ excess small-scale variance, while spatial phase accuracy is tested separately below.

\subsection{Cross-correlation coherence $C(k)$}
\label{sec:metric_ck}

The squared coherence between the predicted map $\hat{I}$ and the ground truth $I$ is
\begin{equation}
  C_{\hat{I},I}(k) = \frac{|\langle \tilde{\hat{I}}(\mathbf{k})\,
               \tilde{I}^*(\mathbf{k})\rangle_k|^2}
              {\langle|\tilde{\hat{I}}(\mathbf{k})|^2\rangle_k\,
               \langle|\tilde{I}(\mathbf{k})|^2\rangle_k},
  \label{eq:coherence}
\end{equation}
where $\langle\cdot\rangle_k$ denotes the average over the annulus at spatial frequency $k$. The complex cross-spectrum must be averaged over each annulus before the absolute square is taken, because reversing that order yields $C(k) \approx 1$ identically. Here $C(k) = 1$ denotes exact phase agreement within the annulus and $C(k) = 0$ denotes uncorrelated phases. Unlike $P(k)$, which tests spectral amplitude only, $C(k)$ tests whether structures are recovered at their correct spatial positions.

As the phase-coherence scale we report $\theta_{0.9}$, the angular scale at which $C(k)$, smoothed over five bins, first falls below $0.9$ as $k$ increases toward smaller scales. To record where phase correlation drops substantially rather than where it first departs from unity, our summary tables also report $\theta_{0.5}$, defined identically at threshold $0.5$.

From $C(k)$ we compute two relative summary diagnostics. The first is the coherence mutual-information (MI) efficiency $\eta$,
\begin{equation}
    \eta = I(X^{\rm DSB}; X) / I(Y; X)\,,
    \label{eq:mi}
\end{equation}
which compares the prediction $X^{\rm DSB}$ and the input $Y$ against the reference $X$ through
\begin{equation}
    I(Z;\,X) = -\tfrac{1}{2}
    \int \ln[1 - C_{Z,X}(k)]\,dk\,.
    \label{eq:decorr}
\end{equation}
\noindent For jointly Gaussian Fourier modes with squared correlation $C(k)$, the integrand equals their mutual information per mode. For non-Gaussian ISM fields, Equation~\ref{eq:decorr} instead serves as a linear-correlation Gaussian proxy weighted uniformly in $dk$, where $\eta > 1$ indicates higher integrated linear coherence than the input.

The second diagnostic is the coherence-scale ratio
\begin{equation}
    f_\theta = \theta_{0.9}^{\rm in}/\theta_{0.9}^{\rm DSB}\,.
    \label{eq:ftheta}
\end{equation}
Because pure Gaussian beam smoothing preserves phase, $\theta_{0.9}^{\rm in}$ is set by input noise and grid resampling rather than by beam width. Across all four benchmarks, both $\theta_{0.9}^{\rm in}$ and $\theta_{0.9}^{\rm DSB}$ lie coarser than the input beam. Replacing mirror extension with outer Tukey or Hann tapers shifts $\eta$ and $f_\theta$ noticeably while leaving $\beta$ (Section~\ref{sec:discussion_resolution}) at the input beam nearly unchanged. We therefore base our primary SR claims on $\beta(k)$ and $F$, reporting $\eta$ and $f_\theta$ as secondary summaries.

\subsection{Coherent transfer function $\beta(k)$}
\label{sec:metric_beta}

Evaluating $P(k)$ and $C(k)$ separately leaves complementary ambiguities. A map with misplaced small-scale features can match $P(k)$, while a map with suppressed small-scale amplitude can still achieve high $C(k)$. We therefore combine both into the coherent transfer function,
\begin{equation}
  \beta(k) \;=\; \sqrt{C(k)\,
  \frac{P_{\rm DSB}(k)}{P_{\rm true}(k)}}\, .
  \label{eq:beta}
\end{equation}
In each wavenumber annulus, $\beta(k)$ equals the modulus of the least-squares regression slope of the reconstruction on the ground truth, measuring the fraction of true sky amplitude recovered in place.\footnote{Writing the annulus-averaged cross-spectrum as $X(k) = \langle \tilde{\hat{I}}\,\tilde{I}^{*}\rangle_k$, Equation~\ref{eq:coherence} gives $C = |X|^{2}/(P_{\rm DSB}P_{\rm true})$, and so $\beta = |X|/P_{\rm true}$ and $P_{\rm DSB}$ cancels. Minimizing $\langle|\tilde{\hat{I}} - b\,\tilde{I}|^{2}\rangle_k$ over complex $b$ yields $b = X/P_{\rm true}$.} Here $\beta(k) = 1$ means that the component of the prediction coherent with the reference has full true amplitude. Uncorrelated excess power can still coexist and must be checked jointly through $C(k)$ and $P(k)$.

If the coherent component of the reconstruction differs from the reference by an effective Gaussian beam of FWHM $\theta_{\rm b}$, then $\beta(k) = \exp(-2\pi^{2}\sigma_{\rm b}^{2}k^{2})$ with $\sigma_{\rm b} = \theta_{\rm b}/2.355$, and so $\theta_{\rm b}$ can be fitted directly from $\ln\beta$ versus $k^{2}$. In our per-dataset tables we report $\beta$ at the input beam FWHM alongside $\theta_{\beta=0.5}$, the largest angular scale at which $\beta(k)$ drops below $0.5$.

On observational benchmarks the reference map equals $S + N$, combining true sky signal $S$ with instrumental noise $N$. When $N$ is additive and uncorrelated with both $S$ and the prediction, $C(k)$ and $\beta(k)$ are attenuated by $S/(S+N)$ and the denominator of $F$ increases, making all three conservative lower bounds on true sky recovery. By contrast, scale-dependent filtering of the reference, such as ACT high-pass filtering at large scales, leaves $C(k)$ unchanged while raising $\beta(k)$ on filtered modes. Reference noise affects both numerator and denominator in $\eta$ and $f_\theta$ with no fixed sign.

\subsection{Higher-order statistics}
\label{sec:metric_nongauss}

Because Galactic dust emission is strongly non-Gaussian \citep[e.g.,][]{2019A&A...629A.115A}, we evaluate three families of higher-order statistics on a common valid rectangle in each benchmark. First, we measure the standardized one-point intensity PDF via skewness, excess kurtosis, and the high-intensity tail ratio $(Q_{99.9}-Q_{50})/(Q_{84}-Q_{16})$ constructed from intensity percentiles $Q_p$. Second, we compute the skewness and excess kurtosis of isotropic undecimated starlet wavelet coefficients \citep{2007ITIP...16..297S} at dyadic scales $2^{j}$\,px for $j\ge1$. Third, we compute the excursion-set Minkowski functionals $V_1$, measuring boundary length per unit area, and $V_2$, measuring Euler characteristic per unit area \citep{1994A&A...288..697M, 1998MNRAS.297..355S}. Both functionals are evaluated across Gaussian-equivalent area-fraction thresholds $\nu_A \in [-2.5, 2.5]$ \citep{1987ApJ...319....1G}, matching the morphological diagnostics of ForSE and FORSE+ \citep{2021ApJ...911...42K, 2024A&A...686A.290Y}. Fixing $\nu_A$ equalizes excursion area $V_0$ across maps so that $V_1$ and $V_2$ isolate geometry independently of calibration and the one-point PDF.

Because \astrodsb{} achieves an intermediate effective resolution rather than the native resolution of the sharper telescope, we compare against the reference map smoothed to both the fine and coarse edges of each reference band from Section~\ref{sec:metric_pk}. As a Gaussian-phase null control that shares the exact $P(k)$ of \astrodsb{}, we generate Hermitian phase-randomized surrogates of each prediction \citep{1992PhyD...58...77T}. For each statistic vector $\mathbf{S}$, we map skewness through $\arcsinh$ and Pearson kurtosis through $\log_{10}$ so that extreme fine-scale tails do not dominate, and compute the relative distance ratio
\begin{equation}
  R = \frac{\| \mathbf{S}_{\rm DSB} - \mathbf{S}_{\rm ref} \|}{\| \mathbf{S}_{\rm in} - \mathbf{S}_{\rm ref} \|}\,.
  \label{eq:R}
\end{equation}
Values $R < 1$ indicate closer agreement with the resolution-matched reference $\mathbf{S}_{\rm ref}$ than the input achieves. We claim SR improvement only when $R < 1$ holds at both band edges while the phase-randomized control gives $R > 1$. 

In Section~\ref{sec:results_sources}, we complement these field statistics with SR performance indicators based on localized astronomical objects.

\section{Results}
\label{sec:results}

\subsection{Generalization to unseen I100 simulations}
\label{sec:results_ood}

\begin{figure*}
  \centering
  \includegraphics[width=\textwidth]{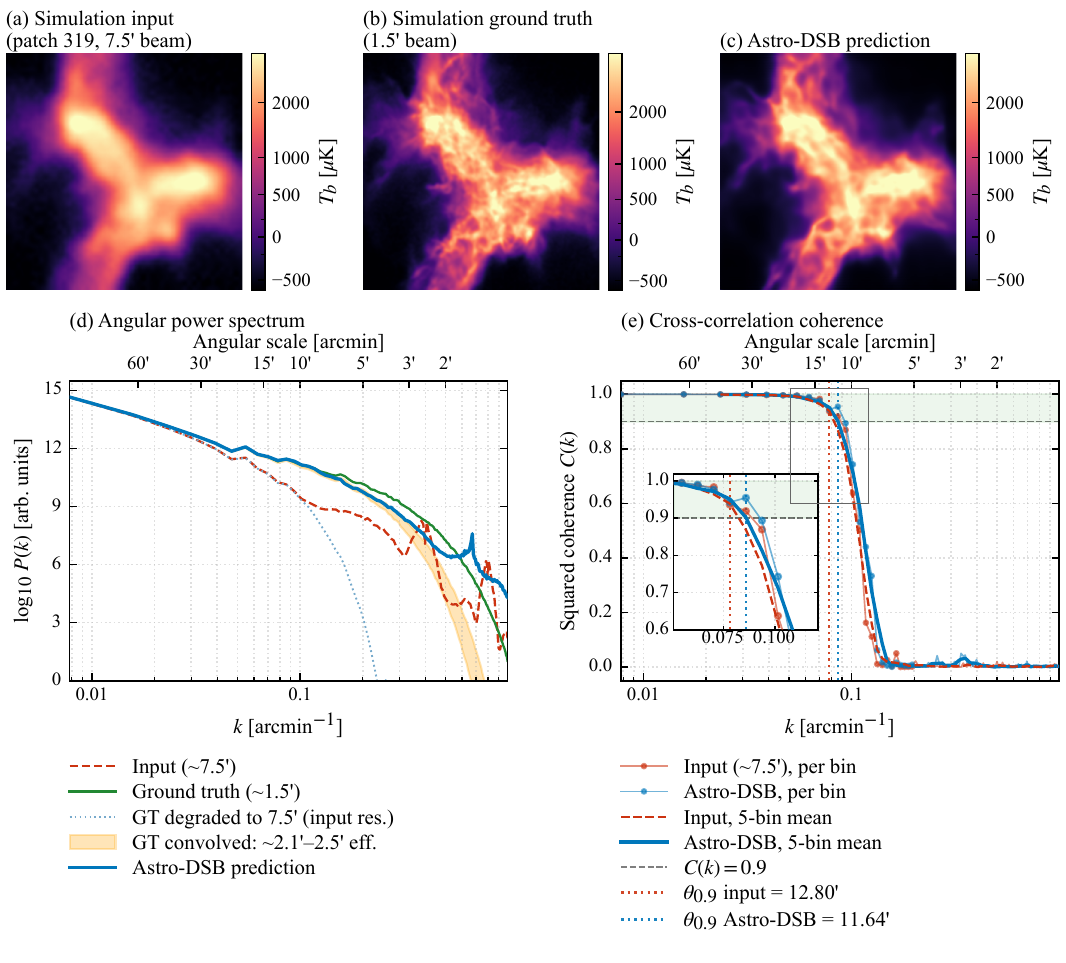}
  \caption{Evaluation on one of the 266 unseen I100 simulation patches, with population medians reported in Table~\ref{tab:fom_i100} and a median patch shown in Appendix~\ref{app:median}. (a) Input ($7\farcm5$ beam). (b) Simulation ground truth ($1\farcm5$ beam). (c) \astrodsb{} prediction. (d) Angular power spectra of the ground truth (green), prediction (blue), input (red dashed), and ground truth convolved to the input beam (dotted), with the orange band bracketing the ground truth convolved to $2\farcm1$--$2\farcm5$ effective resolution and the narrow spike near $1\farcm5$ arising from the network ripple characterized in Appendix~\ref{app:stripe}. (e) Squared coherence with the ground truth per wavenumber bin (thin lines with markers) and as a running mean over five bins (thick lines), with vertical dotted lines marking $\theta_{0.9}$, where the running mean first falls below $0.9$ (Section~\ref{sec:metric_ck}). Because the bins of a $256\times256$\,px patch are $(128')^{-1}$ wide, $\theta_{0.9}$ near $10'$ changes in steps of about $1'$, and the inset enlarges the crossing. See Section~\ref{sec:results_ood}.}
  \label{fig:i100}
\end{figure*}

In this section, we evaluate \astrodsb{} on unseen simulations from the 80 held-out I100 fields, comprising 40 \textsc{Starforge} continuum snapshots (Section~\ref{sec:data_synth}) and 40 \textsc{SKIRT} radiative-transfer galleries (Section~\ref{sec:data_skirt}) at four patches per field. Because the validation loader hashes $20\%$ of its 320 slots to the synthetic turbulence generator of Section~\ref{sec:data_pipeline}, we exclude those 54 non-I100 slots and evaluate the 266 genuine I100 patches across all 80 fields. Including the 54 turbulence slots would slightly lower median two-point recovery.

Figure~\ref{fig:i100} displays an illustrative I100 patch in our five-panel diagnostic layout, while Table~\ref{tab:fom_i100} reports population medians and 16th--84th percentile intervals across all 266 patches. Visually, \astrodsb{} reconstructs sharp filamentary ridges and dense knots from the blurred $7\farcm5$ input without smoothing toward a mean field. In the input power spectrum of Figure~\ref{fig:i100}(d), large angular scales follow the differential Gaussian beam separating the $7\farcm5$ input from the $1\farcm5$ truth. Smaller scales flatten onto the $2\%$ coarse-grid white-noise floor and rise gently near Nyquist from bicubic upsampling, matching the exact validation forward model. On this patch, the predicted spectrum matches the ground truth closely at large scales and tracks the $2\farcm1$--$2\farcm5$ convolved-truth band across intermediate scales, including 12 of 14 bins over $7'$--$4'$. Below $1\farcm7$, it rises above the truth alongside the narrow network ripple near $1\farcm5$ that is removed in our released maps (Appendix~\ref{app:stripe}). The figures of merit of this patch are $\eta = 1.09$, $F = 0.48$, $f_\theta = 1.10$, and $\beta(7\farcm5) = 0.21$, against population medians of $1.15$, $0.70$, $1.07$, and $0.65$ (Table~\ref{tab:fom_i100}). Its distance ratios $R$ against the fine and coarse references are $0.03$ and $0.07$ for the one-point PDF, $0.56$--$0.76$ for the wavelet moments, and $0.66$ and $0.83$ for $V_1$, whereas $V_2$ reaches $1.07$ and $1.06$, slightly farther from the resolution-matched truth than the input.

Because this illustrative patch happens to sit in the lower decile of $\beta$, Appendix~\ref{app:median} displays and discusses results for the held-out I100 patch closest to the joint population median across our four two-point metrics.

Across all 266 patches, \astrodsb{} recovers a median band-power fraction of $F = 0.70$ (Table~\ref{tab:fom_i100}). We quote per-patch medians throughout because cloud rms intensities span more than four orders of magnitude, which would weight simple means heavily toward the brightest clouds. As spatial wavenumber increases across intermediate sub-beam scales, the median predicted-to-true power ratio stays near unity above $10'$, declines gradually across $10'$--$2'$, and crosses unity below $1\farcm6$. Because the $1\farcm5$ ground-truth beam suppresses true variance exponentially near Nyquist, that fine-scale tail contributes under $0.5\%$ to the map rms and reflects a slightly narrower effective output beam learned from the training distribution (Section~\ref{sec:data_pipeline}).

Phase-sensitive cross-spectra in Figure~\ref{fig:i100}(e) and Table~\ref{tab:fom_i100} reveal at what scales the reconstructed structure sits at the true sky positions. At the $7\farcm5$ input beam, \astrodsb{} lifts the median coherent transfer function more than twentyfold to $\beta = 0.65$ and sharpens the half-amplitude scale $\theta_{\beta=0.5}$ by more than a factor of two, accompanied by consistent gains in $\theta_{0.5}$, $f_\theta$, and $\eta$. Median phase coherence vanishes below ${\sim}4'$. Across the unseen I100 suite, our model therefore separates cleanly into three spatial regimes. It recovers phase-accurate structure down to ${\sim}4'$, supplies realistic sub-beam variance without phase alignment across $4'$--$1\farcm6$, and adds weak uncorrelated texture below the truth beam where we make no claim.

We discuss the non-Gaussian $R$ metrics of Table~\ref{tab:fom_i100} alongside the real-sky benchmarks in Section~\ref{sec:results_nongauss}.

\begin{table}[ht]
\centering
\caption{Figures of merit on the 266 held-out I100 simulation patches (Section~\ref{sec:results_ood}).}
\label{tab:fom_i100}
{\footnotesize
\begin{tabular}{lccc}
\hline\hline
Quantity & Input & \astrodsb{} & Phase-randomized \\
\hline
\multicolumn{4}{l}{Two-point coherence, transfer, and power} \\
$\theta_{0.9}$ [arcmin], $C(k)$ first below $0.9$ & $10.67$\,[9.85, 11.64] & $10.67$\,[8.00, 11.64] & -- \\
$\theta_{0.5}$ [arcmin], $C(k)$ first below $0.5$ & $8.53$\,[7.53, 9.14] & $7.53$\,[4.92, 9.14] & -- \\
$\theta_{\beta=0.5}$ [arcmin], $\beta(k)$ first below $0.5$ & $16.00$\,[16.00, 16.00] & $6.74$\,[4.27, 8.00] & -- \\
$\beta$ at the input beam FWHM ($7\farcm5$) & $0.03$\,[0.02, 0.03] & $0.65$\,[0.29, 0.95] & -- \\
$f_\theta$ (Equation~\ref{eq:ftheta}) & 1 & $1.07$\,[1.00, 1.21] & -- \\
$\eta$ (Equation~\ref{eq:mi}) & 1 & $1.15$\,[1.05, 1.58] & -- \\
$F$ (Equation~\ref{eq:F}) & 0 & $0.70$\,[0.38, 1.05] & -- \\
\hline
\multicolumn{4}{l}{Non-Gaussian distance ratio $R$ (Equation~\ref{eq:R}), fine / coarse reference} \\
One-point PDF & 1 & $0.17$ / $0.26$ & $3.95$ / $4.30$ \\
Wavelet skewness & 1 & $0.34$ / $0.36$ & $2.79$ / $2.83$ \\
Wavelet kurtosis & 1 & $0.39$ / $0.47$ & $2.55$ / $2.67$ \\
Minkowski $V_1$ (boundary length) & 1 & $0.37$ / $0.39$ & $2.38$ / $3.01$ \\
Minkowski $V_2$ (Euler characteristic) & 1 & $0.71$ / $0.74$ & $3.27$ / $4.09$ \\
\hline
\end{tabular}}

\vspace{2pt}\parbox{0.95\linewidth}{\footnotesize Notes. Entries are medians over the 266 genuine I100 patches with 16th--84th percentiles in brackets, for an input beam of $7\farcm5$ and a ground-truth beam of $1\farcm5$ (Section~\ref{sec:data_pipeline}). The input column lists the baseline values of $f_\theta$, $\eta$, $F$, and $R$. Values of $R$ are reported against the ground truth smoothed to the fine and coarse edges of the reference band ($2\farcm1$ / $2\farcm5$), where $R < 1$ indicates closer agreement with the resolution-matched truth than the input achieves. The phase-randomized control randomizes the Fourier phases of the \astrodsb{} prediction at fixed $P(k)$.}
\end{table}
 
\subsection{ACT DR6: resolution and image fidelity}
\label{sec:results_act}

\begin{figure*}
  \centering
  \includegraphics[width=\textwidth]{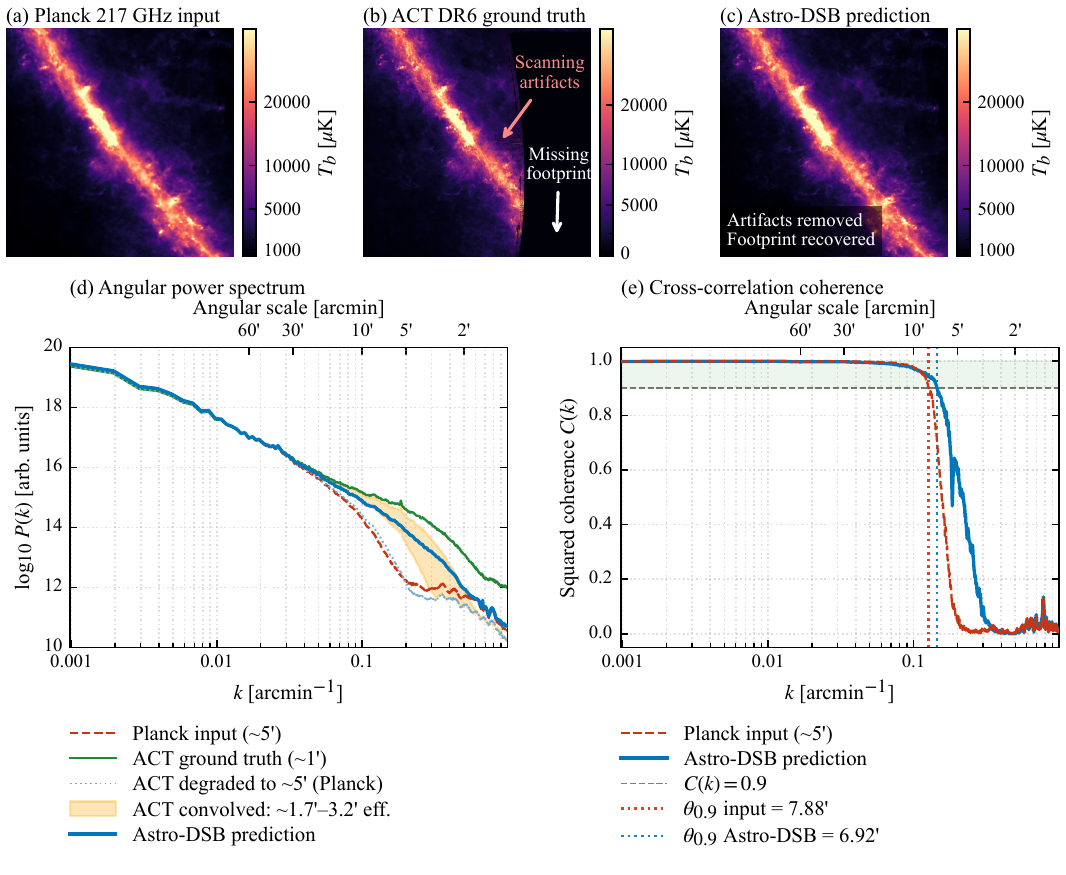}
  \caption{Evaluation on the ACT\,DR6 220\,GHz validation region ($2048\times2048$\,px, ${\approx}17\degr\times17\degr$, $173.0$\,deg$^2$ valid ACT area). (a) \planck{} 217\,GHz input (${\sim}5'$ beam). (b) ACT\,DR6 220\,GHz reference (${\sim}1'$ beam), showing ground-based scan stripes and the western footprint boundary. (c) \astrodsb{} prediction inferred from \planck{} alone, displayed on the same asinh color scale as panel~(a). (d) Angular power spectra, with ACT convolved to the input beam (dotted) and to $1\farcm7$--$3\farcm2$ effective resolution (orange band). (e) Squared coherence with ACT, with vertical dotted lines marking $\theta_{0.9}$. See Section~\ref{sec:results_act}.
  }
  \label{fig:comprehensive}
\end{figure*}

Turning from synthetic tests to matched-frequency sky observations, Figure~\ref{fig:comprehensive} and Table~\ref{tab:fom_act} present our primary real-sky benchmark on the Galactic Center validation field of Section~\ref{sec:data_test_act}. Visually, the ACT\,DR6 220\,GHz reference in Figure~\ref{fig:comprehensive}(b) exhibits inclined scan-synchronous stripes, large-scale atmospheric filtering, and a sharp western survey boundary. Because \astrodsb{} starts solely from the \planck{} 217\,GHz map in Figure~\ref{fig:comprehensive}(a), its reconstruction in Figure~\ref{fig:comprehensive}(c) avoids ACT scan stripes and preserves diffuse large-scale emission. It also infills filamentary dust structure smoothly across the unmeasured western wedge where ACT coverage ends.

In the angular power spectrum of Figure~\ref{fig:comprehensive}(d), the \planck{} input falls steeply below ACT across sub-beam scales. \astrodsb{} lifts this sub-beam spectrum into the $1\farcm7$--$3\farcm2$ convolved-ACT reference band across $96\%$ of wavenumber bins over $10'$--$2'$, while recovering a modest total fraction $F = 0.12$ relative to the noisy $1'$ ACT map. Applying the automated $95\%$-bin check over $10'$--$2'$ (Section~\ref{sec:metric_pk}) yields consistent effective-resolution brackets in both $P(k)$ and real-space $\Delta$-variance (Appendix~\ref{app:dvar}). In particular, $\Delta$-variance gives a tighter $2\farcm6$--$3\farcm3$ range matching our cross-spectral beam fit in Section~\ref{sec:results_posterior}.

Cross-correlation diagnostics in Figure~\ref{fig:comprehensive}(e) and Table~\ref{tab:fom_act} verify that this added variance aligns spatially with real sky structures. Both the input and the prediction remain tightly coherent with ACT on large angular scales where \planck{} and ACT share high signal-to-noise modes. Across the beam transition, \astrodsb{} extends phase correlation and sharpens $\theta_{\beta=0.5}$ by nearly a factor of two (Table~\ref{tab:fom_act}). At the $5'$ \planck{} beam, the single-draw coherent transfer function rises from $\beta = 0.01$ in the input to $\beta = 0.33$ in \astrodsb{}, recovering one third of the true sky amplitude in place before coherence vanishes below ${\sim}3'$.

\begin{table}[ht]
\centering
\caption{Figures of merit on the \planck{} 217\,GHz to ACT\,DR6 220\,GHz validation region (Section~\ref{sec:results_act}).}
\label{tab:fom_act}
{\footnotesize
\begin{tabular}{lccc}
\hline\hline
Quantity & Input & \astrodsb{} & Phase-randomized \\
\hline
\multicolumn{4}{l}{Two-point coherence, transfer, and power} \\
$\theta_{0.9}$ [arcmin], $C(k)$ first below $0.9$ & $7.88$ & $6.92$ & -- \\
$\theta_{0.5}$ [arcmin], $C(k)$ first below $0.5$ & $6.40$ & $4.57$ & -- \\
$\theta_{\beta=0.5}$ [arcmin], $\beta(k)$ first below $0.5$ & $12.19$ & $6.40$ & -- \\
$\beta$ at the input beam FWHM ($5\farcm0$) & $0.01$ & $0.33$ & -- \\
$f_\theta$ (Equation~\ref{eq:ftheta}) & 1 & $1.14$ & -- \\
$\eta$ (Equation~\ref{eq:mi}) & 1 & $1.09$ & -- \\
$F$ (Equation~\ref{eq:F}) & 0 & $0.12$ & -- \\
\hline
\multicolumn{4}{l}{Non-Gaussian distance ratio $R$ (Equation~\ref{eq:R}), fine / coarse reference} \\
One-point PDF & 1 & $0.58$ / $0.07$ & $3.70$ / $7.51$ \\
Wavelet skewness & 1 & $0.23$ / $0.48$ & $7.21$ / $12.08$ \\
Wavelet kurtosis & 1 & $0.25$ / $0.51$ & $6.49$ / $11.14$ \\
Minkowski $V_1$ (boundary length) & 1 & $1.10$ / $1.55$ & $0.91$ / $13.54$ \\
Minkowski $V_2$ (Euler characteristic) & 1 & $1.06$ / $1.09$ & $0.95$ / $9.41$ \\
\hline
\end{tabular}}

\vspace{2pt}\parbox{0.95\linewidth}{\footnotesize Notes. Same quantities as Table~\ref{tab:fom_i100}, measured on the single $2048\times2048$\,px validation field of Figure~\ref{fig:comprehensive} with reference band edges $1\farcm7$ / $3\farcm2$.}
\end{table}

\subsection{Cross-instrument generalization: Planck to Herschel/SPIRE in Spider-1}
\label{sec:results_herschel}

\begin{figure*}
  \centering
  \includegraphics[width=\textwidth]{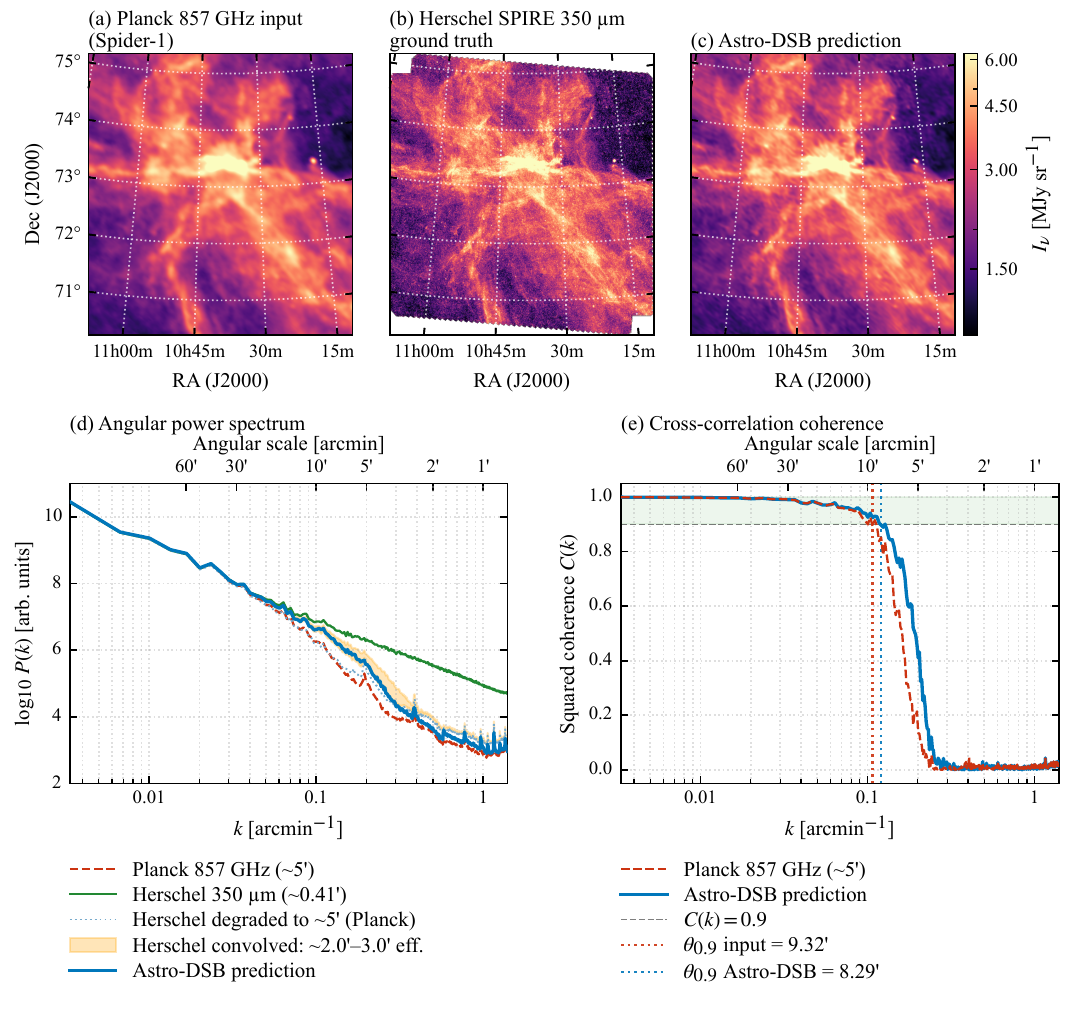}
  \caption{Evaluation on the Spider-1 cirrus field ($21.1$\,deg$^2$ valid \herschel{} coverage). (a) \planck{} 857\,GHz input (${\sim}4\farcm6$ beam). (b) \herschel{} SPIRE 350\,\micron{} reference (${\sim}0\farcm41$ native beam on $20''$ binned pixels), showing the irregular scan boundary. (c) \astrodsb{} prediction. (d) Angular power spectra, with the \herschel{} map degraded to the input beam (dotted) and convolved to $2\farcm0$--$3\farcm0$ effective resolution (orange band). (e) Squared coherence with \herschel{}, with vertical dotted lines marking $\theta_{0.9}$. See Section~\ref{sec:results_herschel}.}
  \label{fig:spider}
\end{figure*}

To test whether our learned dust prior transfers across instruments at higher submillimeter frequencies without retraining, Figure~\ref{fig:spider} and Table~\ref{tab:fom_spider} evaluate \planck{} 857\,GHz at ${\sim}4\farcm6$ resolution against \herschel{} SPIRE 350\,\micron{} on the Spider-1 field (Section~\ref{sec:data_herschel}). Rescaling the \herschel{} map to match the median intensity of the \planck{} input aligns only the overall normalization of $P(k)$ and leaves spectral shapes, $C(k)$, and scale ratios invariant. Visually, \astrodsb{} sharpens the diffuse cirrus network across the valid \herschel{} footprint and continues the reconstruction smoothly outside the SPIRE scan boundary from \planck{} alone.

In Figure~\ref{fig:spider}(d), the predicted power spectrum rises out of the \planck{} beam trough to track the $2\farcm0$--$3\farcm0$ convolved-\herschel{} band across intermediate scales, including 41 of 45 bins over $10'$--$4'$. That match represents an effective resolution gain of ${\sim}2\times$ over the $4\farcm6$ \planck{} beam. Integrated out to the $20''$ grid Nyquist, the total band-power fraction stays low at $F = 0.02$ only because the effective binned SPIRE resolution lies nearly nine times finer than the \planck{} beam.

In Figure~\ref{fig:spider}(e) and Table~\ref{tab:fom_spider}, \astrodsb{} boosts squared phase coherence substantially across the $10'$--$5'$ beam transition while improving $\theta_{0.9}$, $\theta_{0.5}$, $f_\theta$, and $\eta$. The coherent transfer function sharpens $\theta_{\beta=0.5}$ markedly and rises more than fourfold from $0.04$ to $0.17$ at the $4\farcm6$ input beam before coherence vanishes below $4'$. Dust priors trained solely on synthetic maps therefore transfer across space observatories at $350\,\micron$ without retraining.

\begin{table}[ht]
\centering
\caption{Figures of merit on the \planck{} 857\,GHz to \herschel{} SPIRE 350\,\micron{} Spider-1 field (Section~\ref{sec:results_herschel}).}
\label{tab:fom_spider}
{\footnotesize
\begin{tabular}{lccc}
\hline\hline
Quantity & Input & \astrodsb{} & Phase-randomized \\
\hline
\multicolumn{4}{l}{Two-point coherence, transfer, and power} \\
$\theta_{0.9}$ [arcmin], $C(k)$ first below $0.9$ & $9.32$ & $8.29$ & -- \\
$\theta_{0.5}$ [arcmin], $C(k)$ first below $0.5$ & $6.35$ & $5.23$ & -- \\
$\theta_{\beta=0.5}$ [arcmin], $\beta(k)$ first below $0.5$ & $10.29$ & $6.78$ & -- \\
$\beta$ at the input beam FWHM ($4\farcm6$) & $0.04$ & $0.17$ & -- \\
$f_\theta$ (Equation~\ref{eq:ftheta}) & 1 & $1.12$ & -- \\
$\eta$ (Equation~\ref{eq:mi}) & 1 & $1.14$ & -- \\
$F$ (Equation~\ref{eq:F}) & 0 & $0.02$ & -- \\
\hline
\multicolumn{4}{l}{Non-Gaussian distance ratio $R$ (Equation~\ref{eq:R}), fine / coarse reference} \\
One-point PDF & 1 & $0.26$ / $1.46$ & $3.63$ / $9.29$ \\
Wavelet skewness & 1 & $0.35$ / $0.41$ & $2.28$ / $2.98$ \\
Wavelet kurtosis & 1 & $0.39$ / $0.44$ & $2.28$ / $3.01$ \\
Minkowski $V_1$ (boundary length) & 1 & $0.56$ / $0.40$ & $1.65$ / $6.13$ \\
Minkowski $V_2$ (Euler characteristic) & 1 & $0.78$ / $0.86$ & $3.19$ / $9.97$ \\
\hline
\end{tabular}}

\vspace{2pt}\parbox{0.95\linewidth}{\footnotesize Notes. Same quantities as Table~\ref{tab:fom_i100}, measured on the Spider-1 field of Figure~\ref{fig:spider} with reference band edges $2\farcm0$ / $3\farcm0$.}
\end{table}

\subsection{Cross-domain generalization: \hst{} to \jwst{} in M83}
\label{sec:results_m83}

\begin{figure*}
  \centering
  \includegraphics[width=\textwidth]{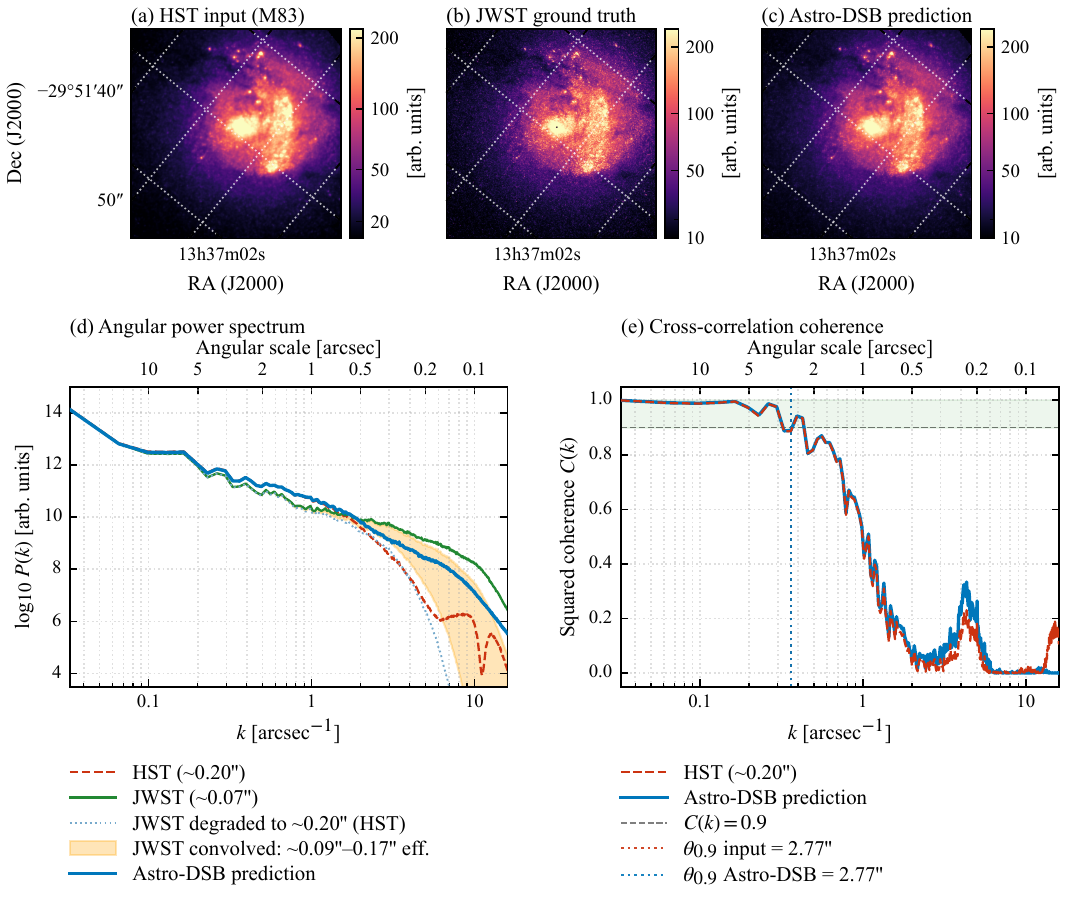}
  \caption{Evaluation on the registered $30\farcs5\times30\farcs5$ central region of M83 (Section~\ref{sec:data_m83}). (a) \hst{} WFC3/IR F160W input (${\sim}0\farcs20$ PSF). (b) \jwst{} NIRCam F150W reference (${\sim}0\farcs07$ PSF). (c) \astrodsb{} prediction. (d) Angular power spectra, with \jwst{} degraded to the \hst{} PSF (dotted) and convolved to $0\farcs09$--$0\farcs17$ effective resolution (orange band). (e) Squared coherence with \jwst{}. See Section~\ref{sec:results_m83}.
  }
  \label{fig:m83}
\end{figure*}

Pushing our model beyond Galactic thermal dust emission, Figure~\ref{fig:m83} and Table~\ref{tab:fom_m83} present our cross-domain test on the registered central disk of M83, translating \hst{} WFC3/IR F160W at ${\sim}0\farcs20$ toward \jwst{} NIRCam F150W at ${\sim}0\farcs07$ (Section~\ref{sec:data_m83}). Visually, \astrodsb{} sharpens nuclear dust lanes, spiral-arm ridges, and star-forming knots blurred by the \hst{} PSF, while generating heavier fine-scale wavelet tails at the pixel scale (Section~\ref{sec:results_nongauss}).

In Figure~\ref{fig:m83}(d), predicting on the twofold grid recovers $F = 0.16$ of the sub-beam power deficit, compared with $F = 0.04$ on both the native \jwst{} grid and the threefold grid, where $\beta(0\farcs20)$ reaches only $0.13$ and $0.06$, respectively (Section~\ref{sec:data_m83}). Across intermediate angular scales between $1''$ and $0\farcs2$, the predicted power spectrum falls inside the $0\farcs09$--$0\farcs17$ convolved-\jwst{} band in $73\%$ of wavenumber bins, consistent with real-space $\Delta$-variance at fine lags (Appendix~\ref{app:dvar}). Over $0\farcs3$--$0\farcs8$, both \hst{} and the prediction sit mildly above \jwst{} plausibly because F160W and F150W sample slightly different near-infrared bandpasses across stellar populations and dust lanes.

In Figure~\ref{fig:m83}(e) and Table~\ref{tab:fom_m83}, the input and prediction coherence curves coincide down to ${\sim}1''$, leaving large-scale coherence summaries near their input baselines. Across the \hst{} PSF cut-off around $0\farcs2$--$0\farcs3$, however, \astrodsb{} lifts squared coherence noticeably and raises $\beta$ at the $0\farcs20$ \hst{} PSF elevenfold from $0.02$ to $0.22$, before both maps lose coherence at finer scales.

\begin{table}[ht]
\centering
\caption{Figures of merit on the \hst{} F160W to \jwst{} F150W M83 field (Section~\ref{sec:results_m83}).}
\label{tab:fom_m83}
{\footnotesize
\begin{tabular}{lccc}
\hline\hline
Quantity & Input & \astrodsb{} & Phase-randomized \\
\hline
\multicolumn{4}{l}{Two-point coherence, transfer, and power} \\
$\theta_{0.9}$ [arcsec], $C(k)$ first below $0.9$ & $2.77$ & $2.77$ & -- \\
$\theta_{0.5}$ [arcsec], $C(k)$ first below $0.5$ & $1.02$ & $0.98$ & -- \\
$\theta_{\beta=0.5}$ [arcsec], $\beta(k)$ first below $0.5$ & $0.71$ & $0.71$ & -- \\
$\beta$ at the input beam FWHM ($0\farcs20$) & $0.02$ & $0.22$ & -- \\
$f_\theta$ (Equation~\ref{eq:ftheta}) & 1 & $1.00$ & -- \\
$\eta$ (Equation~\ref{eq:mi}) & 1 & $0.97$ & -- \\
$F$ (Equation~\ref{eq:F}) & 0 & $0.16$ & -- \\
\hline
\multicolumn{4}{l}{Non-Gaussian distance ratio $R$ (Equation~\ref{eq:R}), fine / coarse reference} \\
One-point PDF & 1 & $1.42$ / $1.29$ & $2.95$ / $1.76$ \\
Wavelet skewness & 1 & $1.09$ / $1.08$ & $2.31$ / $2.18$ \\
Wavelet kurtosis & 1 & $1.14$ / $1.14$ & $2.40$ / $2.26$ \\
Minkowski $V_1$ (boundary length) & 1 & $0.83$ / $0.26$ & $0.28$ / $3.21$ \\
Minkowski $V_2$ (Euler characteristic) & 1 & $0.84$ / $0.90$ & $0.99$ / $3.73$ \\
\hline
\end{tabular}}

\vspace{2pt}\parbox{0.95\linewidth}{\footnotesize Notes. Same quantities as Table~\ref{tab:fom_i100}, measured in arcseconds on the registered M83 field of Figure~\ref{fig:m83} with reference band edges $0\farcs09$ / $0\farcs17$.}
\end{table}

\begin{figure}
  \centering
  \includegraphics[width=\columnwidth]{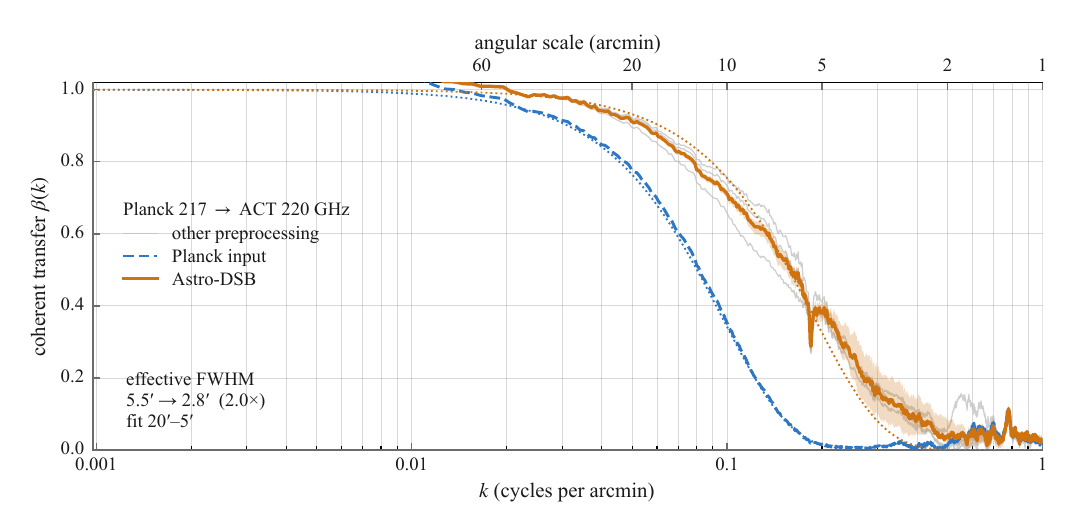}
  \caption{Coherent transfer function $\beta(k)$ (Equation~\ref{eq:beta}) on the ACT\,DR6 validation region for the \planck{} 217\,GHz input (blue dashed) and the mean of 12 \astrodsb{} posterior draws (orange, differing from the single draw of Table~\ref{tab:fom_act}). Thin gray curves show three alternative resamplings of the \textsc{HEALPix} input onto the ACT grid, the shaded band shows the 16th--84th percentile across draws (narrower than the line above $10'$), and dotted curves show Gaussian beams fitted over $20'$--$5'$ ($5\farcm50$ for the input and $2\farcm81$ for \astrodsb{}). See Section~\ref{sec:results_posterior}.}
  \label{fig:beta}
\end{figure}

\subsection{Coherent resolution gain on ACT}
\label{sec:results_posterior}

Because the reverse bridge is stochastic, a single \astrodsb{} output represents one posterior sample rather than a deterministic mean. To characterize the ensemble on sky data, we generated 12 independent draws across the ACT validation region using 100 bridge evaluations per tile and the EMA weights. Within each draw, overlapping tiles share a global spatial noise realization so that Hann blending preserves coherent stochastic structure across tile seams. To separate sampler variance from input preparation and weight uncertainty, we ran the same 12 noise realizations through four versions of the \planck{} 217\,GHz input differing only in their \textsc{HEALPix}-to-CAR resampling kernel. We also generated eight draws with active U-Net dropout at fixed bridge noise.

Figure~\ref{fig:beta} compares $\beta(k)$ for the \planck{} input and the 12-draw posterior mean. Across the $10'$--$5'$ beam transition, \astrodsb{} boosts coherent amplitude transfer more than fourfold to $0.53$ alongside high spatial phase coherence. Fitting a Gaussian beam over $20'$--$5'$ yields $5\farcm50$ for the grid-reprojected \planck{} input and $2\farcm81$ for \astrodsb{}, a coherent resolution sharpening of a factor of $2.0$ that also persists under wider $40'$--$10'$ fits. This $2\farcm81$ cross-spectral resolution sits cleanly inside the $\Delta$-variance and $P(k)$ brackets of Section~\ref{sec:results_act}. Because independent ACT detector noise and scan stripes attenuate $C(k)$ whereas ACT large-scale filtering can elevate $\beta(k)$ (Section~\ref{sec:metric_beta}), $2\farcm81$ is more likely to overestimate the true effective beam than to underestimate it, without forming a strict mathematical bound.

At sub-beam scales below $5'$, coherent recovery falls off rapidly, dropping below $\beta = 0.1$ near $2\farcm7$ and showing no measurable gain below $2'$. Varying the input resampling kernel shifts sub-beam $\beta$ by roughly one quarter across the four variants even though comparison against an exact spherical-harmonic band-limited resampling shows that all four inputs carry identical sky information. That spread therefore reflects network sensitivity to pixel-grid interpolation kernels rather than sky content. Because sub-beam transfer already falls rapidly toward $2'$, we restrict our primary SR claim on ACT to scales down to ${\sim}2\farcm8$ and treat finer features as weakly constrained.

\begin{figure*}
  \centering
  \includegraphics[width=\textwidth]{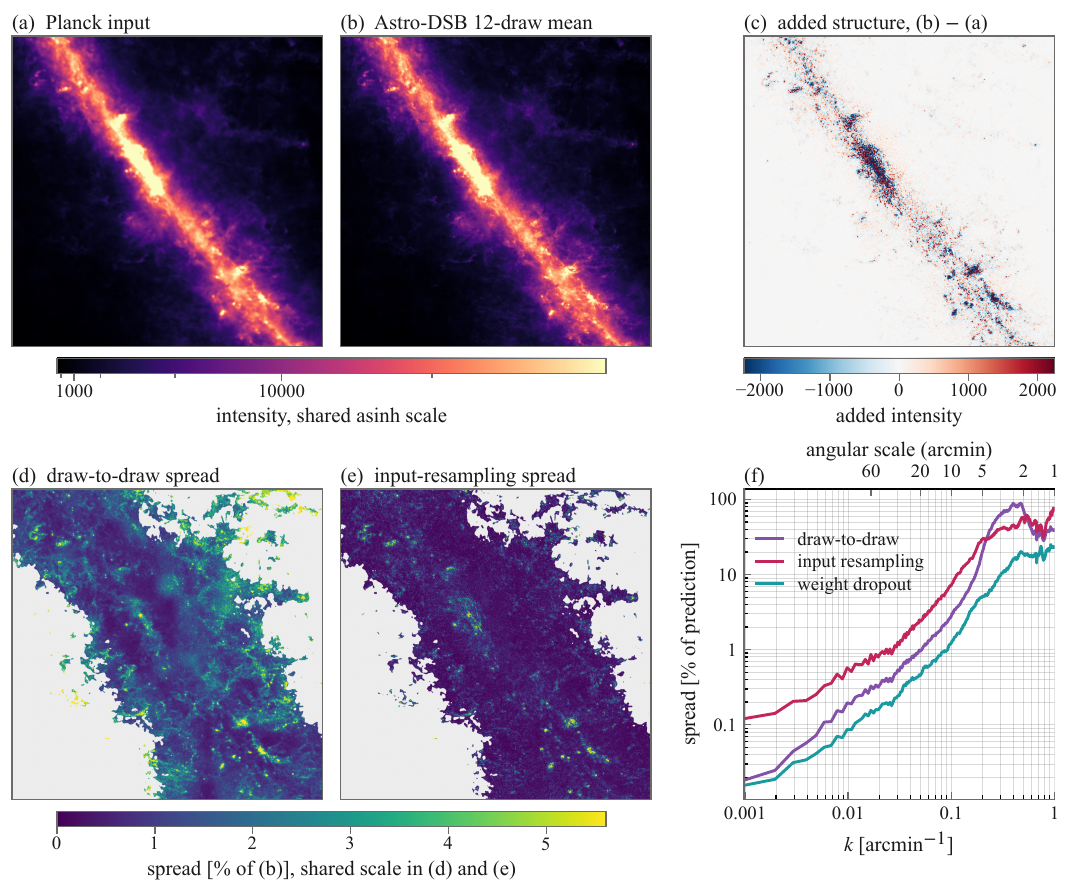}
  \caption{Reproducibility of \astrodsb{} across draws and input resamplings on the ACT\,DR6 validation region, evaluated without reference to ACT. (a) \planck{} 217\,GHz input and (b) 12-draw posterior mean on a shared asinh scale. (c) Sub-beam residual added by the posterior mean relative to the input ($13\%$ of input rms). (d) Pixel-wise spread across the 12 draws at fixed input and weights and (e) across the four \textsc{HEALPix} resampling variants at fixed noise, shown as percentages of panel~(b) on a common color scale with pixels below the 40th percentile of panel~(b) masked. (f) Scale-resolved fractional spreads from bridge sampling, input resampling, and weight dropout. See Section~\ref{sec:results_reproducibility}.}
  \label{fig:posterior}
\end{figure*}

\subsection{Reproducibility of the reconstruction}
\label{sec:results_reproducibility}

Figure~\ref{fig:posterior} examines how consistently \astrodsb{} generates the same sub-beam features across repeated runs on the ACT validation field without reference to ACT. Subtracting the \planck{} input from the 12-draw mean in Figure~\ref{fig:posterior}(c) isolates the sub-beam component added by our model, which carries $13\%$ of the input rms and concentrates selectively along bright dust filaments rather than filling background sky uniformly.

In pixel space, total fractional variation stays near $1\%$ across the 12 bridge draws and even smaller across the four input resamplings because well-constrained large-scale \planck{} modes dominate map brightness (Figures~\ref{fig:posterior}d and~e). Decomposing fractional spread across angular bands in Figure~\ref{fig:posterior}(f) reveals a clean crossover at the $5'$ \planck{} beam. Above $5'$, spatially coherent input-resampling differences form the leading systematic, staying below $5\%$ above $10'$ and rising moderately across $10'$--$5'$. Below $5'$, broadband bridge stochasticity overtakes resampling and reaches roughly $70\%$ of the sub-beam amplitude over $5'$--$2'$, while network-weight dropout remains negligible at every scale.

These ensemble spreads quantify algorithmic reproducibility rather than calibrated posterior error bars that would include systematic errors. If the posterior were calibrated against the true sky, the rms residual between ACT and the ensemble mean would match the draw-to-draw spread, whereas the observed ACT residual exceeds the ensemble spread by $5$--$14\times$ across angular bands. Even after allowing for ACT noise, scan stripes, and high-pass filtering, repeated draws from a single trained network substantially underpredict total sub-beam uncertainty where \planck{} lacks information, and so we claim no posterior calibration. Instead, Figure~\ref{fig:posterior} demonstrates high algorithmic stability down to the $5'$ input beam. Furthermore, lowering the reverse-bridge step count from 100 to 10 leaves both beam-scale $\beta$ and the fitted effective beam virtually unchanged.

\begin{figure*}
  \centering
  \includegraphics[width=\textwidth]{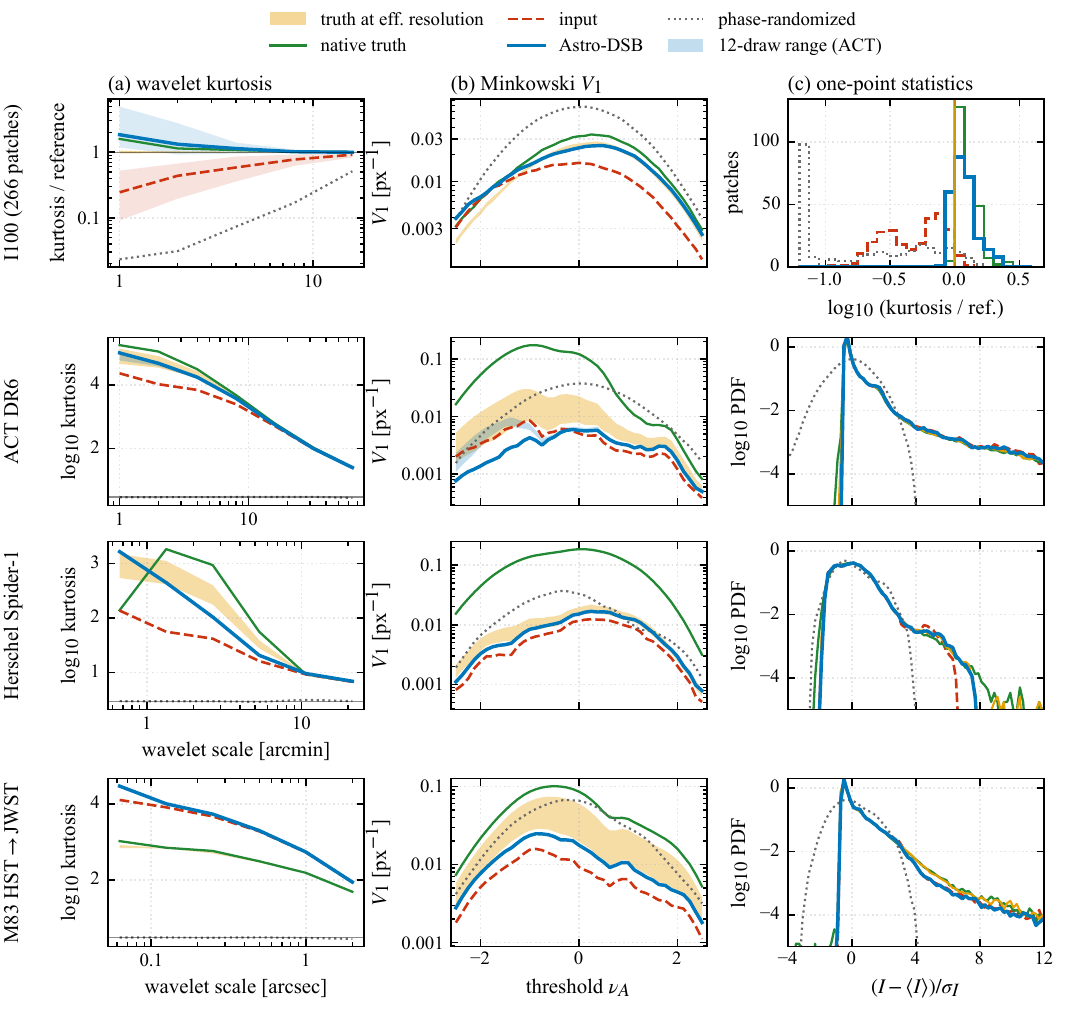}
  \caption{Non-Gaussian diagnostics across I100 (266 patches), ACT (blue band showing 12 posterior draws), Spider-1, and M83, compared against truth references at the effective resolution band (orange) and phase-randomized controls sharing the exact $P(k)$ of \astrodsb{} (gray dotted). (a) Starlet wavelet kurtosis across dyadic scales. (b) Excursion-set Minkowski boundary length $V_1$ versus Gaussian-equivalent threshold $\nu_A$ (Euler characteristic $V_2$ ratios are listed in Tables~\ref{tab:fom_i100}--\ref{tab:fom_m83}). (c) One-point statistics, showing the kurtosis-ratio histogram across the 266 I100 patches (top, values below $10^{-1.2}$ grouped in the leftmost bin) and standardized intensity PDFs for ACT, Spider-1, and M83. In the I100 row, panels~(a) and~(c) show per-patch ratios to the geometric mean of the two band-edge references (median and 16th--84th percentiles in panel~a), while panel~(b) shows patch medians. See Section~\ref{sec:results_nongauss}.}
  \label{fig:nongauss}
\end{figure*}

\subsection{Non-Gaussian structure}
\label{sec:results_nongauss}

Beyond two-point correlations, Figure~\ref{fig:nongauss} and the lower blocks of Tables~\ref{tab:fom_i100}--\ref{tab:fom_m83} test higher-order ISM morphology against resolution-matched references at both edges of each effective-resolution band (Section~\ref{sec:metric_nongauss}). Across all three Galactic dust benchmarks, \astrodsb{} brings multiscale starlet skewness and kurtosis substantially closer to the sky than the input does, achieving $R \le 0.51$ at both band edges (Figure~\ref{fig:nongauss}a and Tables~\ref{tab:fom_i100}--\ref{tab:fom_spider}). Phase-randomized surrogates sharing the identical $P(k)$ perform far worse, with $R > 2.2$ in every case. Our diffusion bridge therefore restores coherent cross-scale filamentary phase alignments rather than simply boosting small-scale variance. In Figure~\ref{fig:nongauss}(c), the standardized one-point intensity PDF likewise improves at both band edges on I100 and ACT, and improves at the fine band edge on Spider-1 while exceeding the coarse-edge reference. On ACT, the brightest $0.004\%$ of pixels carry $98\%$ of the fourth moment of the reference map, and so the one-point statistics there follow a few bright compact sources whose peak intensity depends strongly on the reference smoothing. The excess kurtosis of the reference falls from $1.2\times10^3$ at $1\farcm7$ to $3.4\times10^2$ at $3\farcm2$, close to the predicted $3.6\times10^2$, and so the ACT one-point $R$ drops from $0.58$ at the fine edge to $0.07$ at the coarse edge (Table~\ref{tab:fom_act}).

Excursion-set Minkowski functionals depend strongly on survey regime (Figure~\ref{fig:nongauss}b and Tables~\ref{tab:fom_i100}--\ref{tab:fom_m83}). Filamentary boundary length $V_1$ and Euler characteristic $V_2$ improve substantially across thresholds on I100 and Spider-1, where the beam ratio is widest and reference maps lack ground-based scan stripes, with all phase-randomized controls remaining well above unity. On ACT, however, neither $V_1$ nor $V_2$ improves over \planck{} in single draws or across the 12-draw ensemble, and predicted boundary lengths fall below both observations at negative $\nu_A$. Below its effective reconstructed beam, \astrodsb{} also produces heavier fine-scale wavelet kurtosis tails than the native reference in I100 and M83. On cross-domain M83 (Table~\ref{tab:fom_m83}), higher-order results remain mixed, as one-point and wavelet moments do not improve over \hst{}, and although $V_1$ and $V_2$ move closer to \jwst{}, the phase-randomized control matches fine-edge $V_1$ even more closely.

\begin{figure*}
  \centering
  \includegraphics[width=\textwidth]{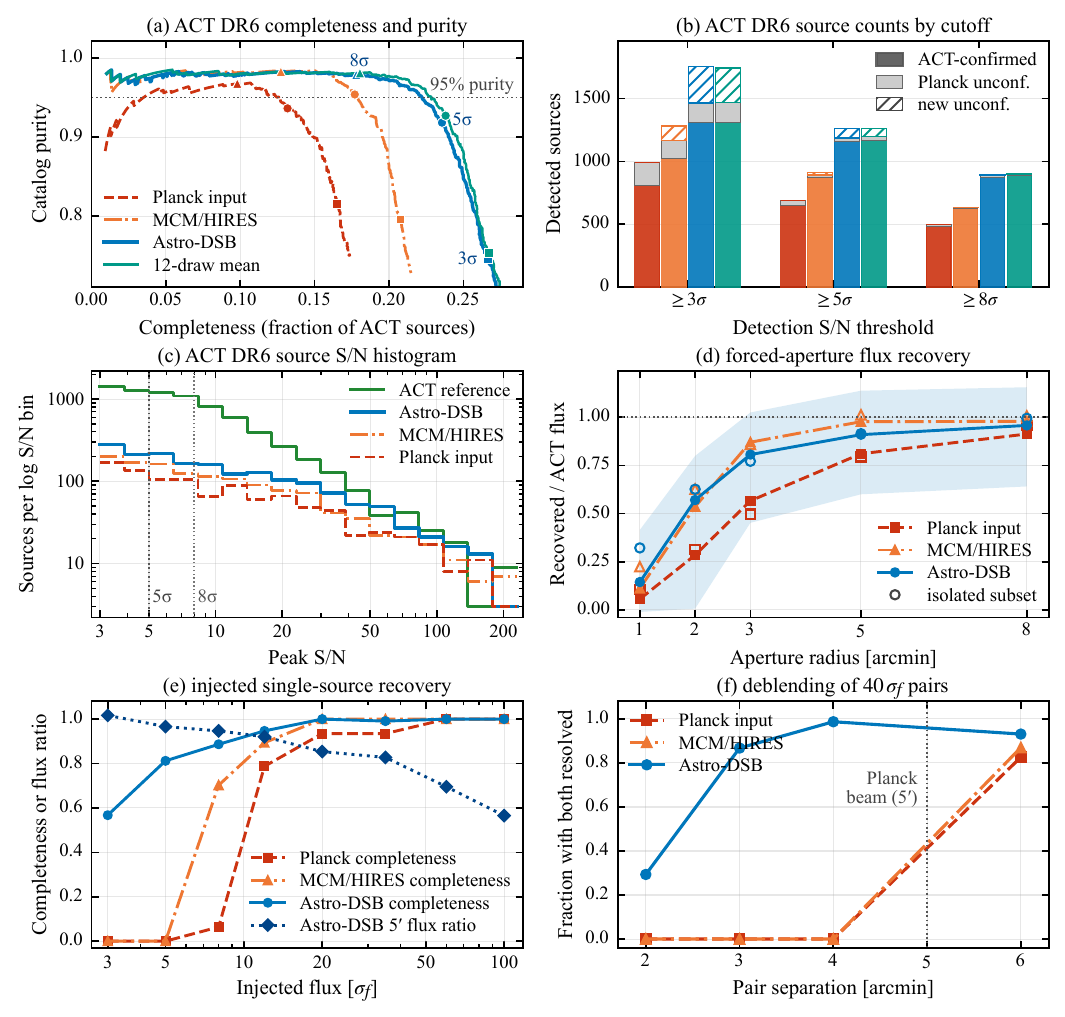}
  \caption{Compact-source evaluation comparing the \planck{} input (red dashed), MCM/HIRES deconvolution (orange dash-dotted, \citealt{1990AJ.....99.1674A}), \astrodsb{} (blue solid), and the 12-draw \astrodsb{} mean (teal solid) on the ACT\,DR6 validation region. (a) Completeness versus purity down to $2.5\sigma$ under exact one-to-one matching within $3\farcm0$ of the $4{,}910$ ACT $5\sigma$ sources, marking $8\sigma$ (triangles), $5\sigma$ (circles), and $3\sigma$ (squares) cutoffs and $95\%$ purity (dotted). (b) Detected source counts at ${\ge}\,3\sigma$, ${\ge}\,5\sigma$, and ${\ge}\,8\sigma$ (colors as in panel~a), stacked into ACT-confirmed peaks (solid), peaks that match the \planck{} input but not ACT (gray), and new unconfirmed peaks that match neither (hatched). (c) Differential peak $\mathrm{S/N}$ histogram (${\rm S/N}\ge3$, $0.11$\,dex bins) alongside the $1'$ ACT reference (green), marking $5\sigma$ and $8\sigma$. (d) Forced-aperture flux ratios across $r = 1'$--$8'$ at true ACT positions (filled symbols and 16th--84th percentile band for all sources, open symbols for isolated sources). (e) Artificial-source completeness ($3$--$100\,\sigma_f$) and \astrodsb{} $5'$ flux ratio (dotted diamonds) averaged over 12 draws across $46$--$47$ sites per bin. (f) Fraction of $40\,\sigma_f$ pairs with both components resolved at $5\sigma$ versus separation. See Section~\ref{sec:results_sources}.}
  \label{fig:sources}
\end{figure*}

\section{Compact sources}
\label{sec:results_sources}

To complement continuous field statistics with SR performance indicators based on localized astronomical objects, we evaluate compact-source positional accuracy, false-source generation, sub-beam deblending, and aperture photometry across all four datasets. We apply the same peak-finding pipeline to the low-resolution input, the high-resolution reference, a 20-iteration classical Maximum Correlation Method deconvolution (MCM/HIRES) baseline \citep{1990AJ.....99.1674A}, and \astrodsb{}. In each map we subtract a diffuse background produced by smoothing to five times the reference PSF, matched-filter this residual with the reference PSF, and then extract local peaks above uniform cutoffs of $3\sigma$, $5\sigma$, and $8\sigma$ of each map's filtered rms. We also sweep the detection threshold continuously down to $2.5\sigma$ under exact per-threshold one-to-one nearest-neighbor matching to trace completeness against purity. Testing broader $2\farcm8$ or $5\farcm0$ matched filters on the \planck{} 217\,GHz input lowers its ACT completeness substantially, confirming that a uniform reference-PSF filter favors rather than penalizes the baseline. A detection counts as confirmed if it lies within $r_{\rm match}$ of a reference $5\sigma$ peak, using $3\farcm0$ on the three dust datasets and $0\farcs20$ on M83. It counts as unconfirmed if it matches neither the reference $5\sigma$ list nor the input list at the same cutoff. We measure the random-coincidence rate $f_{\rm rand}$ from $\cos\delta$-weighted random positions inside each valid footprint and report chance-corrected purity $P_{\rm corr} = (P - f_{\rm rand})/(1 - f_{\rm rand})$.

\subsection{Source recovery, completeness, and purity}

On the $173.0$\,deg$^2$ ACT validation field, \astrodsb{} recovers substantially more ACT-confirmed compact sources than both the \planck{} input and MCM/HIRES while maintaining comparable high catalog purity above $90\%$ after chance correction (Figures~\ref{fig:sources}a--c and Table~\ref{tab:sources}). ACT\,DR6 contains detector white noise, scan-stripe residuals, and faint sources pushed above the detection threshold by positive noise fluctuations, the Eddington bias \citep{1913MNRAS..73..359E}. None of these has a counterpart in \planck{}, and so a large share of faint ACT peaks cannot be recovered from \planck{} alone. These ACT-only peaks cap the apparent completeness of every method below $28\%$ even down to $2.5\sigma$, while accidental matches to uncorrelated ACT noise peaks occur only at the random sky rate subtracted in $P_{\rm corr}$.

Varying the $\mathrm{S/N}$ cutoff moves each method smoothly along its completeness--purity trajectory in Figure~\ref{fig:sources}(a) and systematically changes the detected sources in Figure~\ref{fig:sources}(b). \astrodsb{} lifts the differential $\mathrm{S/N}$ count distribution toward the ACT reference across the entire detected flux range in Figure~\ref{fig:sources}(c). Across $3\sigma$, $5\sigma$, and $8\sigma$ thresholds, \astrodsb{} consistently yields the highest source counts and ACT completeness, with new unconfirmed detections falling below $1\%$ at $8\sigma$ (Table~\ref{tab:sources}). 

At a fixed $95\%$ catalog purity, \astrodsb{} recovers $76\%$ more ACT sources than \planck{} and $24\%$ more than MCM/HIRES, with slightly larger gains in the 12-draw posterior mean. At $5\sigma$, $5.9\%$ of single-draw detections, or $5.1\%$ in the 12-draw mean, match neither ACT nor \planck{}, moderately above MCM/HIRES while retaining fewer unconfirmed \planck{} peaks. Multi-draw persistence separates reliable candidates cleanly. Peaks detected across all 12 draws are $95\%$ confirmed by ACT compared with half of peaks appearing in only one or two draws at the same brightness, and stripe filtering alters every source metric negligibly.

Most of these unconfirmed $5\sigma$ detections trace faint real sources below the $5\sigma$ cutoff in ACT and \planck{} rather than model artifacts. Among the $74$ unconfirmed single-draw peaks, $85\%$ coincide within $3\farcm0$ with an ACT peak above $3\sigma$, far exceeding the $21\%$ random rate measured by shifting their positions by $10'$--$20'$ in random directions. Many also appear in the \planck{} PCCS2E catalog \citep{2016A&A...594A..26P}, which extracts sources at the $5'$ \planck{} beam scale rather than with our $1'$ reference-PSF filter. Inside the PCCS2E footprints defined in the next subsection, $52\%$ match a PCCS2E 217\,GHz source and $61\%$ match a PCCS2E 857\,GHz source within $3\farcm0$. Both rates match those of our ACT-confirmed detections and exceed the shifted-position chance rates of $6\%$ and $10\%$ by more than a factor of five. Higher-frequency checks support this conclusion. In our 857\,GHz reconstruction, which starts from a separate \planck{} band (Section~\ref{sec:release857}), $57\%$ of the $74$ positions coincide within $3\farcm0$ with a peak above $3\sigma$ and $20\%$ with a peak above $5\sigma$, roughly three to six times the $9\%$ and $6\%$ chance rates. Inside the Hi-GAL footprint, $74\%$ of the $31$ positions likewise match a Hi-GAL 350\,\micron{} source within $1\farcm5$, exceeding the $44\%$ chance rate. The next subsection extends catalog cross-matching to all of our 217\,GHz detections, and Section~\ref{sec:release857} evaluates our 857\,GHz reconstruction against PCCS2E 857\,GHz and Hi-GAL 350\,\micron{}.

Table~\ref{tab:sources} shows the same systematic ordering at both $5\sigma$ and $8\sigma$ on Spider-1 and M83 alongside a fine-scale texture trade-off on noiseless I100 simulations. On Spider-1, \astrodsb{} nearly doubles \planck{} completeness at $5\sigma$ above $92\%$ purity and reaches $100\%$ purity at $8\sigma$. 
On registered M83, \astrodsb{} more than doubles \hst{} completeness and outperforms MCM/HIRES at $>99\%$ purity, holding steady even within a tighter $0\farcs10$ match radius. Across the 266 noiseless I100 patches, \astrodsb{} more than doubles MCM/HIRES completeness and triples input completeness. However, its $5\sigma$ purity on I100 drops to $75.6\%$ because uncorrelated fine-scale texture below the $1\farcm5$ truth beam (Section~\ref{sec:results_ood}) creates local maxima when background detector noise is absent.

\subsection{Cross-matching versus catalogs in the ACT footprint}

Cross-matching our $5\sigma$ detections against four published millimeter and submillimeter catalogs in the ACT footprint confirms these gains without relying on ACT or our internal peak finder as truth (Table~\ref{tab:sources}). %
Against \planck{} PCCS2E 217\,GHz sources \citep{2016A&A...594A..26P} within $3\farcm0$, \astrodsb{} raises recovery from under half in our filtered \planck{} baseline to more than three quarters, approaching the $81\%$ that ACT itself achieves.
We compute precision only for detections inside each catalog's footprint, which we approximate by the valid pixels within $12'$ of any catalog source and which covers $44.0$\,deg$^2$ of the $173.0$\,deg$^2$ field for PCCS2E. Footprint precision $P_{\rm foot}$ is the fraction of these detections that match a catalog source within $r_{\rm match}$, and $P_{\rm corr}$ corrects it for chance matches to random positions drawn inside the same footprint. Against PCCS2E, $P_{\rm foot}$ is lower for \astrodsb{} than for \planck{} because PCCS2E is flux-limited by the $5'$ \planck{} beam, whereas our sharper reconstruction also detects fainter real peaks confirmed by ACT. For the same reason, ACT itself reaches only $P_{\rm foot} = 19\%$ against PCCS2E. 

We also cross-matched our $5\sigma$ detections within a stricter $1\farcm5$ radius, half our effective beam, against sub-arcminute Galactic dust clumps from BGPS 1.1\,mm \citep{2013ApJS..208...14G}, ATLASGAL $870\,\micron$ \citep{2014A&A...568A..41U}, and \herschel{} Hi-GAL \citep{2021MNRAS.504.2742E}. Their sources concentrate near the Galactic plane, and so their footprints cover only $17.8$--$37.7$\,deg$^2$. Detections elsewhere in the field do not count as unmatched. Across all three clump surveys, \astrodsb{} roughly doubles \planck{} completeness at similar footprint precision (Table~\ref{tab:sources}), while ACT itself recovers $22\%$--$35\%$ of the clumps.

\subsection{Photometry}

Forced background-subtracted aperture photometry at true source positions confirms flux conservation outside our reconstructed beam (Figure~\ref{fig:sources}(d) and Table~\ref{tab:sources}). As the aperture expands from $1'$ to $8'$ across our ${\sim}2\farcm8$ effective beam, the median recovered-to-reference flux ratio rises smoothly toward unity on both ACT and noiseless I100 maps. Bright embedded ACT cores and isolated ACT sources both match true $8'$ fluxes within $1\%$ on average, while detector noise in faint ACT peaks broadens single-source scatter relative to noiseless I100, where $97\%$ of $8'$ fluxes lie within $\pm20\%$.

\subsection{Injected sources and source pairs}

Finally, injecting synthetic point sources directly into the real \planck{} 217\,GHz map measures sensitivity, sub-beam deblending, and photometry against exact artifact-free truth independent of ACT (Figures~\ref{fig:sources}(e) and~(f)). New detections and $5'$ aperture fluxes are scored relative to paired un-injected reconstructions with identical seeds. \astrodsb{} detects faint $3$--$5\,\sigma_f$ point sources well below the detection threshold of MCM/HIRES and \planck{}, while adding spurious companion peaks at no more than $2\%$ of sites, matching \planck{}. 

For close $40\,\sigma_f$ pairs separated by $2'$--$6'$, \astrodsb{} resolves both components in $87\%$ of sites at $3'$ and nearly all sites at $4'$, whereas both \planck{} and MCM/HIRES resolve none at $\le4'$ and require $6'$ separations to reach comparable recovery (Figure~\ref{fig:sources}(f)).

Whereas MCM/HIRES systematically overestimates $5'$ fluxes of single injected sources by roughly one fifth, \astrodsb{} preserves unbiased fluxes across $3$--$12\,\sigma_f$ before clipping brighter isolated point sources across $20$--$100\,\sigma_f$, as shown by the flux-ratio curve in Figure~\ref{fig:sources}(e). A lone bright point source dominating an otherwise quiet $256\times256$\,px tile exceeds the $2.5\times$ normalization ceiling of Equation~\ref{eq:smart_bounds}, unlike bright ACT cores embedded in extended filaments that raise the local tile rms $\sigma_x$.

\begin{table*}[ht]
\centering
\setlength{\tabcolsep}{2.3pt}
\caption{Compact-source counts, completeness, and purity at uniform $5\sigma$ and $8\sigma$ cutoffs, external-catalog cross-matches, and forced-aperture flux ratios across benchmarks (Section~\ref{sec:results_sources}).}
\label{tab:sources}
{\footnotesize
\begin{tabular}{llcccccccc}
\hline\hline
Dataset ($N_{\rm ref}$) & Method & $N_{5\sigma}$ & $C_{5\sigma}$ & $P_{5\sigma}$ ($P_{\rm corr}$) & New unconf. & $N_{8\sigma}$ & $C_{8\sigma}$ & $P_{8\sigma}$ & $F_{\rm ap}$ \\
\hline
\multicolumn{10}{l}{Internal reference peak catalogs ($C$, $P$, $P_{\rm corr}$, and $5\sigma$ unconfirmed fractions in $\%$, $F_{\rm ap}$ at mid / wide radii)} \\
ACT DR6 ($4{,}910$) & \planck{} input & $691$ & $13.2$ & $93.6$ ($92.5$) & $0.0$ & $497$ & $9.8$ & $96.8$ & $0.57$ / $0.91$ \\
 & MCM/HIRES & $911$ & $17.7$ & $95.4$ ($94.5$) & $2.1$ & $636$ & $12.7$ & $98.3$ & $0.87$ / $0.98$ \\
 & \astrodsb{} & $1{,}260$ & $23.6$ & $91.8$ ($90.2$) & $5.9$ & $893$ & $17.8$ & $97.9$ & $0.81$ / $0.96$ \\
 & DSB (12-draw) & $1{,}261$ & $23.8$ & $92.7$ ($91.3$) & $5.1$ & $903$ & $18.0$ & $98.1$ & $0.81$ / $0.96$ \\
Spider-1 ($250$) & \planck{} input & $36$ & $12.8$ & $88.9$ ($87.9$) & $0.0$ & $9$ & $3.6$ & $100.0$ & $0.63$ / $0.95$ \\
 & MCM/HIRES & $43$ & $16.0$ & $93.0$ ($92.2$) & $0.0$ & $11$ & $4.4$ & $100.0$ & $0.98$ / $1.00$ \\
 & \astrodsb{} & $66$ & $24.4$ & $92.4$ ($91.7$) & $3.0$ & $20$ & $8.0$ & $100.0$ & $0.83$ / $0.98$ \\
M83 ($2{,}063$) & \hst{} input & $334$ & $16.2$ & $100.0$ ($100.0$) & $0.0$ & $169$ & $8.2$ & $100.0$ & $0.68$ / $0.85$ \\
 & MCM/HIRES & $541$ & $26.2$ & $99.8$ ($99.8$) & $0.2$ & $262$ & $12.7$ & $100.0$ & $0.76$ / $0.88$ \\
 & \astrodsb{} & $826$ & $39.8$ & $99.5$ ($99.4$) & $0.4$ & $450$ & $21.7$ & $99.6$ & $0.73$ / $0.89$ \\
I100 ($5{,}035$) & Input & $943$ & $18.0$ & $96.0$ ($95.8$) & $0.0$ & $519$ & $10.0$ & $96.5$ & $0.41$ / $0.85$ \\
 & MCM/HIRES & $1{,}518$ & $28.6$ & $94.8$ ($94.6$) & $3.2$ & $819$ & $15.8$ & $97.1$ & $0.76$ / $0.99$ \\
 & \astrodsb{} & $4{,}179$ & $62.7$ & $75.6$ ($74.6$) & $23.4$ & $2{,}409$ & $40.4$ & $84.5$ & $0.95$ / $0.99$ \\
\hline
\multicolumn{10}{l}{Published external catalogs in the ACT footprint ($5\sigma$ detections for \planck{} input / MCM/HIRES / \astrodsb{})} \\
Catalog ($N_{\rm cat}$) & $r_{\rm match}$ & \multicolumn{2}{c}{$N_{\rm rec}$} & \multicolumn{2}{c}{$C_{5\sigma}$ [\%]} & \multicolumn{2}{c}{$P_{\rm foot}$ [\%]} & \multicolumn{2}{c}{$P_{\rm corr}$ [\%]} \\
\hline
PCCS2E 217\,GHz ($592$) & $3\farcm0$ & \multicolumn{2}{c}{$286$ / $408$ / $455$} & \multicolumn{2}{c}{$48.3$ / $68.9$ / $76.9$} & \multicolumn{2}{c}{$62.9$ / $61.8$ / $49.3$} & \multicolumn{2}{c}{$59.2$ / $58.0$ / $44.1$} \\
BGPS v2.1 $1.1$\,mm ($2{,}065$) & $1\farcm5$ & \multicolumn{2}{c}{$147$ / $198$ / $292$} & \multicolumn{2}{c}{$7.1$ / $9.6$ / $14.1$} & \multicolumn{2}{c}{$51.9$ / $48.3$ / $51.5$} & \multicolumn{2}{c}{$40.4$ / $34.9$ / $39.4$} \\
ATLASGAL $870\,\micron$ ($2{,}296$) & $1\farcm5$ & \multicolumn{2}{c}{$199$ / $255$ / $373$} & \multicolumn{2}{c}{$8.7$ / $11.1$ / $16.2$} & \multicolumn{2}{c}{$53.1$ / $47.8$ / $50.5$} & \multicolumn{2}{c}{$43.8$ / $38.5$ / $40.8$} \\
Hi-GAL clumps ($7{,}638$) & $1\farcm5$ & \multicolumn{2}{c}{$314$ / $466$ / $638$} & \multicolumn{2}{c}{$4.1$ / $6.1$ / $8.4$} & \multicolumn{2}{c}{$64.3$ / $67.2$ / $67.8$} & \multicolumn{2}{c}{$49.3$ / $52.8$ / $53.4$} \\
\hline
\end{tabular}}

\vspace{2pt}\parbox{0.97\linewidth}{\footnotesize Notes. Parentheses in column~1 list reference $5\sigma$ source counts $N_{\rm ref}$ across valid footprints ($173.0$\,deg$^2$ on ACT, $21.1$\,deg$^2$ on Spider-1, $30\farcs5\times30\farcs5$ on M83, and $1{,}210.6$\,deg$^2$ across 266 I100 patches). $N_{5\sigma}$ and $N_{8\sigma}$ list total detected peaks above $5\sigma$ and $8\sigma$ of each map's filtered rms, while $C$ and $P$ denote completeness (against the $5\sigma$ reference catalog) and catalog purity [\%] under one-to-one matching within $r_{\rm match}$ ($3\farcm0$ on ACT, Spider-1, and I100, and $0\farcs20$ on M83), with chance-corrected $5\sigma$ purity $P_{\rm corr}$ [\%] in parentheses. New unconf.\ gives the percentage of $5\sigma$ detections matching neither reference nor input $5\sigma$ peaks ($0.0\%$ by definition for the input), shown hatched in Figure~\ref{fig:sources}(b). The gray stacks there hold the remaining detections, which match an input peak but no reference peak. $F_{\rm ap}$ lists median background-subtracted forced-aperture flux ratios across non-edge true sources at $r = 3'$ / $8'$ on ACT, Spider-1, and I100 and $0\farcs25$ / $0\farcs60$ on M83. Lower rows list matched source counts $N_{\rm rec}$, completeness $C_{5\sigma}$, footprint precision $P_{\rm foot}$, and chance-corrected precision $P_{\rm corr}$ [\%] for \planck{} input / MCM/HIRES / single-draw \astrodsb{} $5\sigma$ catalogs, with precision counted only for detections within $12'$ of a catalog source, against published catalogs \citep{2013ApJS..208...14G, 2014A&A...568A..41U, 2016A&A...594A..26P, 2021MNRAS.504.2742E}.}
\end{table*}

\section{Discussion}
\label{sec:discussion}

\subsection{Cross-dataset resolution performance}
\label{sec:discussion_resolution}

Tables~\ref{tab:fom_i100}--\ref{tab:fom_m83} synthesize two-point and non-Gaussian performance across four regimes of increasing domain shift. Because $\eta$, $f_\theta$, and $F$ normalize against the low-resolution input, a heavily smoothed input compresses disparate tests into similar ratios. By contrast, the coherent transfer function $\beta(k)$ measures the absolute fraction of true sky amplitude placed at the right spatial coordinates and separates our four benchmarks cleanly. We base our primary SR assessment on $\beta(k)$ and $F$, reporting $\eta$ and $f_\theta$ as secondary summaries.

Held-out I100 simulations show the highest median recovery across all metrics, reaching $F = 0.70$ and $\beta = 0.65$ at $7\farcm5$ (Table~\ref{tab:fom_i100}), aided by noise-free ground truth and matched synthetic degradation. At the same time, cloud-to-cloud scatter across individual patches is wide. None of the 266 patches falls below the input in band power, while nearly one fifth exceed true band power and nearly half show $f_\theta \le 1$. Among all metrics, $\beta(7\farcm5)$ exhibits the widest spread, spanning a factor of $3.3$ across the 16th--84th percentiles. Unlike $\eta$, $f_\theta$, and $F$, which integrate across wavenumbers and normalize against the input, $\beta$ compounds amplitude and phase scatter against the truth alone within a single wavenumber annulus that averages relatively few Fourier modes per $256\times256$\,px patch.

On real sky surveys, integrated coherence summaries depend on how the Fourier transform treats the map boundary, whereas beam-scale $\beta$ remains stable. On \planck{}-to-ACT (Table~\ref{tab:fom_act}) and \planck{} 857\,GHz to \herschel{} 350\,\micron{} in Spider-1 (Table~\ref{tab:fom_spider}), replacing mirror extension with outer Hann or Tukey tapers pulls $\eta$ and $f_\theta$ slightly below unity. Even so, beam-scale $\beta$ remains virtually invariant on both fields. It confirms a factor of $2.0$ coherent beam sharpening from $5\farcm50$ to $2\farcm81$ on ACT and a ${\sim}2\times$ effective sharpening on Spider-1, for which $F$ stays small only because the binned SPIRE reference resolves scales nearly nine times finer than the \planck{} beam.

On M83 (Table~\ref{tab:fom_m83}), transfer from \hst{} F160W to \jwst{} F150W recovers moderate sub-beam power with $F = 0.16$ and lifts $\beta(0\farcs20)$ elevenfold to $0.22$. It also more than doubles $5\sigma$ compact-source completeness at $>99\%$ purity (Table~\ref{tab:sources}), while large-scale coherence summaries stay near the input. Because F160W and F150W differ in bandpass, PSF structure, and calibration across stellar populations and dust lanes, the \hst{} input itself has $\beta < 0.6$ even at four times its PSF width. That mismatch bounds the cross-filter coherence attainable by any single-band reconstruction.

Across all four benchmarks, aggregate $F < 1$ reflects partial restoration of sub-beam variance. Phase-coherent recovery terminates at an empirical scale specific to each test, dropping below $\beta = 0.1$ near ${\sim}2\farcm7$ on ACT (Figure~\ref{fig:beta}) and ${\sim}4'$ on I100 and Spider-1. We treat these cutoffs strictly as measured properties of our trained bridge and test datasets rather than universal theoretical limits, as we have no analytical model separating information lost in the forward beam from systematic effects of approximations in our synthetic prior.

\subsection{Noise sensitivity of the resolution gain}
\label{sec:discussion_noise}

\begin{figure*}
  \centering
  \includegraphics[width=\textwidth]{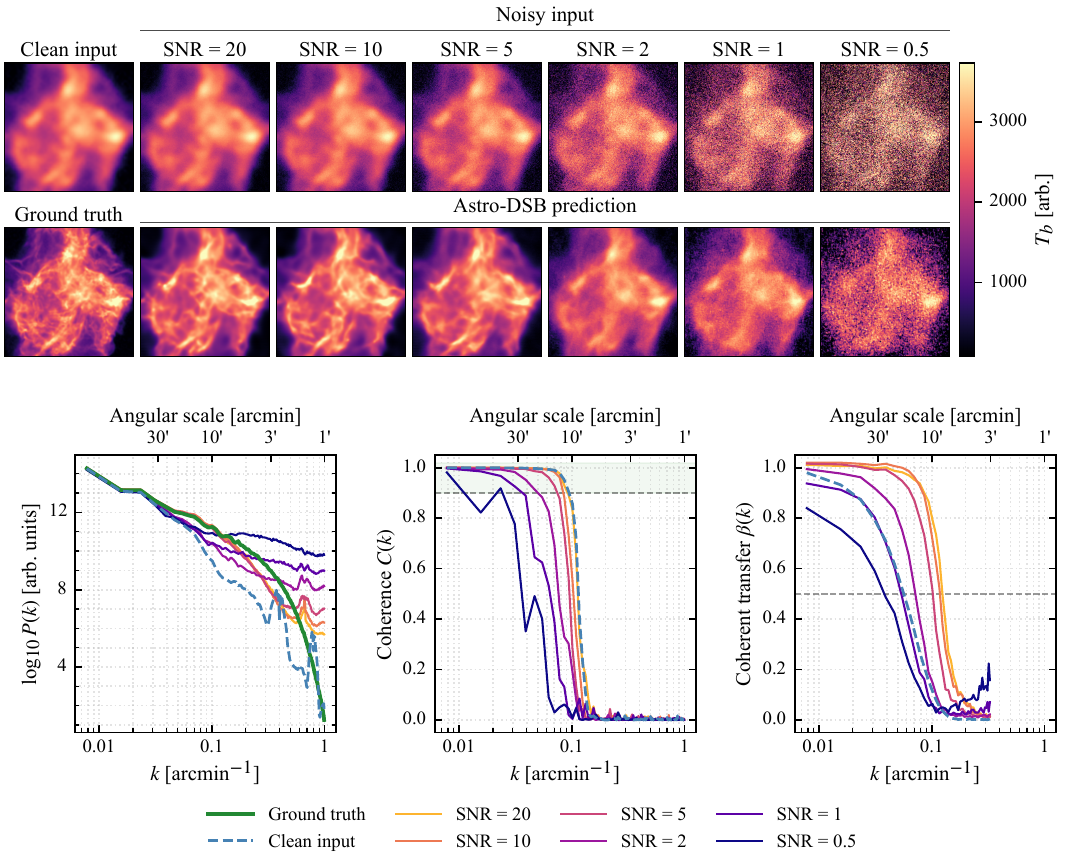}
  \caption{Noise-sensitivity experiment on a representative I100 patch. Top row: beam-convolved $7\farcm5$ inputs from noise-free (left) to ${\rm SNR} = 0.5$ (right, where pixel white-noise rms equals twice the ground-truth rms). Middle row: simulation ground truth ($1\farcm5$, leftmost) and \astrodsb{} predictions from the corresponding noisy inputs on a shared color scale. Bottom row: angular power spectrum $P(k)$ and squared coherence $C(k)$ of this patch for the ground truth (green), clean input (blue dashed), and predictions across SNR levels, and the median coherent transfer function $\beta(k)$ (Equation~\ref{eq:beta}) of the clean input and predictions over all 30 maps of Figure~\ref{fig:noise_curves}, shown at scales coarser than $3'$. See Section~\ref{sec:discussion_noise}.}
  \label{fig:noise_comprehensive}
\end{figure*}

\begin{figure*}
  \centering
  \includegraphics[width=\textwidth]{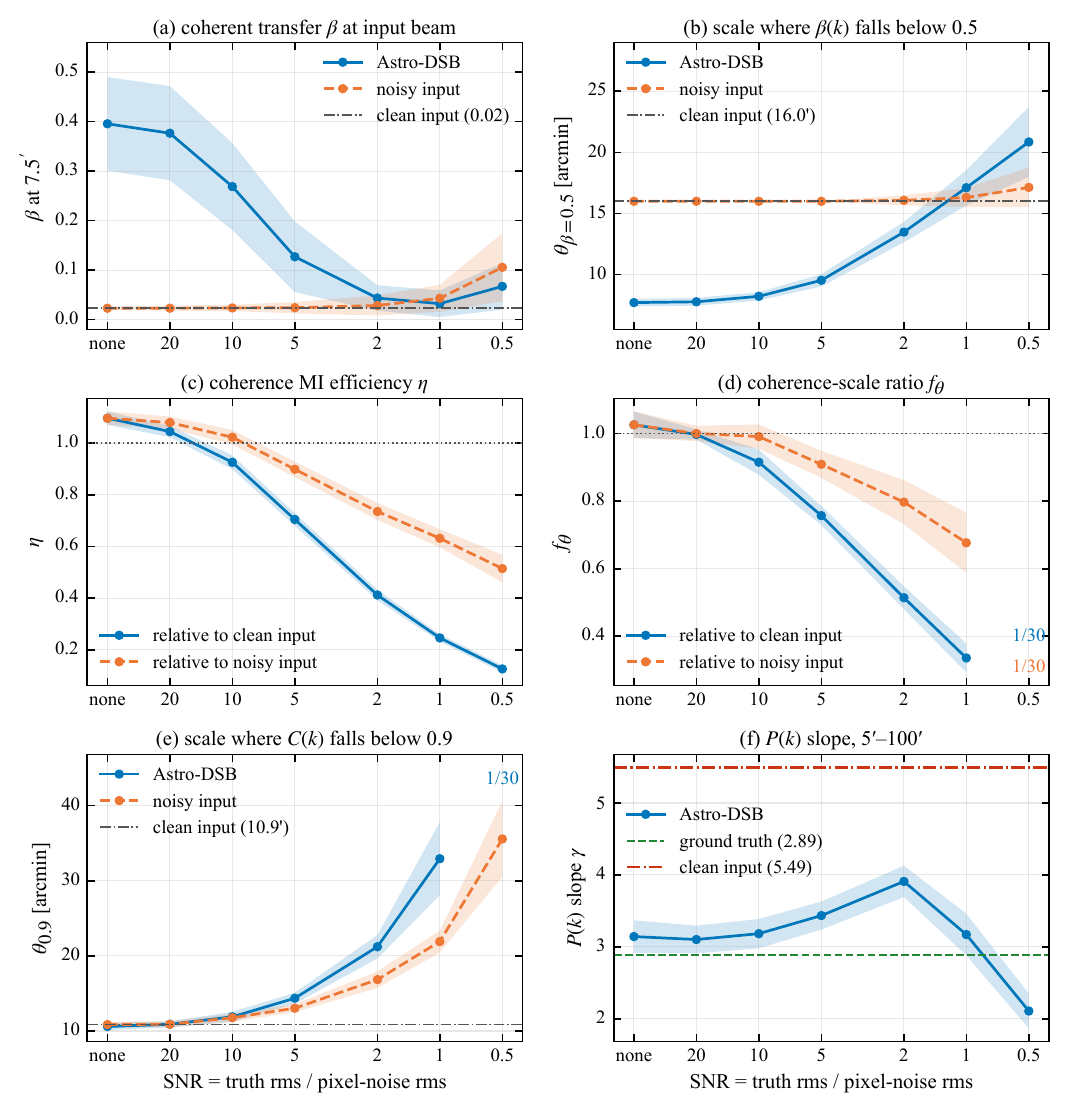}
  \caption{Noise-sensitivity curves across per-pixel input ${\rm SNR} \equiv {\rm RMS}_{\rm true}/\sigma_n$, averaged over 30 I100 realizations (10 fields $\times$ 3 noise draws, shaded bands showing $\pm1\sigma$ scatter). (a) Coherent transfer $\beta$ at the $7\farcm5$ input beam for \astrodsb{} (blue solid), noisy input (orange dashed), and clean input ($0.02$, gray dot-dashed). (b) Half-amplitude scale $\theta_{\beta=0.5}$ where $\beta(k)$ first falls below $0.5$. (c) Coherence MI efficiency $\eta$ and (d) coherence-scale ratio $f_\theta$ relative to the clean input (blue solid) and noisy input (orange dashed). (e) Coherence scale $\theta_{0.9}$ where $C(k)$ first falls below $0.9$. At ${\rm SNR}=0.5$ only one of the 30 predictions has a finite $\theta_{0.9}$ (annotated), and so means and dispersions are omitted there for \astrodsb{} $\theta_{0.9}$ and $f_\theta$. (f) Power-spectrum slope $\gamma$ fitted over $5'$--$100'$, alongside ground truth ($2.89$, green dashed) and clean input ($5.49$, red dot-dashed). See Section~\ref{sec:discussion_noise}.}
  \label{fig:noise_curves}
\end{figure*}

To measure how input noise degrades SR, we injected Gaussian white noise of per-pixel standard deviation $\sigma_n$ onto $0\farcm5$ pixels of clean $7\farcm5$-convolved I100 inputs, defining ${\rm SNR} \equiv {\rm RMS}_{\rm true}/\sigma_n$ relative to the ground-truth map rms. We selected ten I100 fields whose noise-free mean $\eta$ under mirror extension sits close to the $266$-patch population median, and generated three noise realizations per field across ${\rm SNR} \in \{20, 10, 5, 2, 1, 0.5\}$ (Figures~\ref{fig:noise_comprehensive} and~\ref{fig:noise_curves}). Alongside our primary cross-spectral metrics $\beta(7\farcm5)$ and $\theta_{\beta=0.5}$, we evaluate $\eta$ and $f_\theta$ both against the clean input, which penalizes information destroyed by noise, and against the noisy input, which measures net gain over the data provided. We omit $F$ because additive white noise inflates $P_{\rm input}(k)$ across all wavenumbers in Equation~\ref{eq:F}.

Examining first the coherent transfer function explains why filaments in Figure~\ref{fig:noise_comprehensive} remain clearly sharpened in the \astrodsb{} prediction at ${\rm SNR} = 5$ even after integrated $\eta$ falls below unity against both baselines in Figure~\ref{fig:noise_curves}(c). In Figure~\ref{fig:noise_curves}(a), $\beta$ at the $7\farcm5$ input beam stays finite across all 30 maps at every noise level. It declines smoothly from its noise-free level while still exceeding five times the input value at ${\rm SNR} = 5$, as $\theta_{\beta=0.5}$ (Figure~\ref{fig:noise_curves}(b)) coarsens only modestly. The median $\beta(k)$ curves in Figure~\ref{fig:noise_comprehensive} show this decline at every scale coarser than $3'$. Because Equation~\ref{eq:decorr} weights all wavenumbers equally out to Nyquist, uncorrelated high-$k$ white noise pulls $\eta$ below unity while beam-scale recovery around $7\farcm5$--$10'$ remains intact. Only once per-pixel signal-to-noise drops to ${\rm SNR} \le 2$ does $\beta(7\farcm5)$ fall to the input noise floor and $\theta_{\beta=0.5}$ approach the input scale.

In Figures~\ref{fig:noise_curves}(c)--(e), $\eta$ and $f_\theta$ decline steadily with rising noise as $\theta_{0.9}$ shifts to coarser angular scales, until only one of the 30 predictions retains a finite $\theta_{0.9}$ at ${\rm SNR} = 0.5$. Across the same progression, the $5'$--$100'$ power-spectrum slope $\gamma$ of the prediction (Figure~\ref{fig:noise_curves}(f)) exhibits two distinct behaviors. Down to ${\rm SNR} = 2$, $\gamma$ steepens gradually away from the ground-truth slope as the network suppresses noisy small-scale modes, before flattening sharply below the true slope at ${\rm SNR} = 0.5$ once white noise leaks into the output. 

It makes intuitive sense that trying to achieve SR with low SNR data is futile. Because metric crossing points depend in detail on our per-pixel noise definition, $7\farcm5$ beam, and diagnostic choice, we emphasize that these curves are meant to demonstrate inexorable degradation with noise rather than to define a universal SNR threshold.

\begin{figure*}
  \centering
  \includegraphics[width=\textwidth]{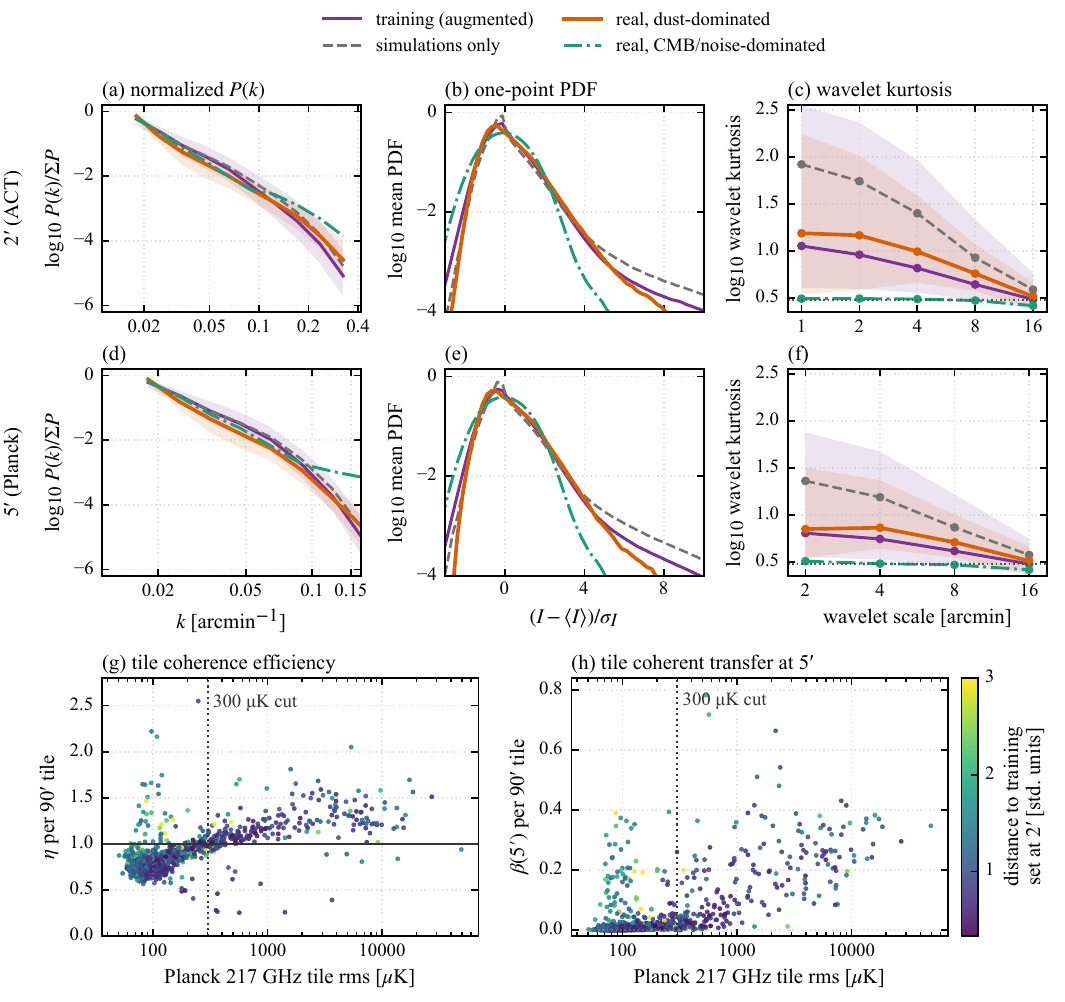}
  \caption{Comparison of synthetic training targets against real sky tiles at matched angular resolution. (a)--(c) At $2'$ resolution, augmented training targets ($16{,}000$ draws, purple) and unaugmented simulation targets ($6{,}415$ draws, gray dashed) compared against all $1{,}782$ valid $90'$ ACT\,DR6 tiles smoothed to $2'$, split at a \planck{} 217\,GHz rms of $300\,\mu$K$_{\rm CMB}$ into dust-dominated ($239$ tiles, orange) and CMB- or noise-dominated ($1{,}543$ tiles, green) regimes, showing normalized $P(k)$, standardized one-point PDF, and starlet wavelet kurtosis across dyadic scales (medians and 16th--84th percentile bands, with Gaussian kurtosis $3$ marked dotted). (d)--(f) Same comparison at $5'$ resolution against \planck{} 217\,GHz. (g) Tile-level $\eta$ and (h) $\beta(5')$ against ACT versus \planck{} 217\,GHz rms (dotted line at $300\,\mu$K$_{\rm CMB}$), colored by the tenth-nearest-neighbor distance to the augmented training set at $2'$. See Section~\ref{sec:discussion_simreal}.}
  \label{fig:simreal}
\end{figure*}

\subsection{Comparison of the training set with the real sky}
\label{sec:discussion_simreal}

Because \astrodsb{} does not see any real-sky pixels during training, we tested directly whether synthetic training patches cover the statistics of the real sky at matched $2'$ and $5'$ resolutions. We drew $16{,}000$ augmented targets from our production loader and $6{,}415$ unaugmented targets from the raw simulations, smoothing each target from its individual drawn beam to $2'$ and $5'$. We compared both sets against all $1{,}782$ valid $90'\times90'$ tiles of the ACT validation split, using ACT\,DR6 smoothed to $2'$ and \planck{} 217\,GHz at ${\sim}5'$. On every patch we measured normalized $P(k)$, $P(k)$ slope, standardized intensity PDF, one-point skewness and kurtosis, multiscale starlet skewness and kurtosis, and Minkowski $V_1$ and $V_2$. We standardize each statistic by its mean and standard deviation across the synthetic set and measure each real tile's Euclidean distance to its tenth-nearest synthetic neighbor. A real tile counts as being covered statistically when this distance falls below the 95th percentile of the tenth-nearest-neighbor distance measured for a random $20\%$ synthetic holdout against the remaining $80\%$.

Figure~\ref{fig:simreal} shows that sky tiles separate cleanly into two physical regimes at a local \planck{} 217\,GHz rms of $300\,\mu$K$_{\rm CMB}$, with dust-dominated tiles above this level (orange in Figures~\ref{fig:simreal}(a)--(f)) and CMB- or noise-dominated tiles below it (green).

Above $300\,\mu$K$_{\rm CMB}$, more than four fifths of the $239$ dust-dominated tiles are covered at both $2'$ and $5'$, reaching $87\%$ and $81\%$ for augmented targets and slightly higher fractions for raw simulations. Their median normalized power spectra match the simulations closely from large scales down to the beam. Our sky augmentations also halve the one-point PDF total-variation mismatch and align multiscale wavelet kurtosis closely with real Galactic dust (Figures~\ref{fig:simreal}(a)--(f)). Below $300\,\mu$K$_{\rm CMB}$, by contrast, fewer than one tenth of the $1{,}543$ CMB- and noise-dominated tiles are covered at $5'$. Those faint background tiles exhibit nearly Gaussian fluctuations near a kurtosis of $3$ (Figure~\ref{fig:simreal}(f)), which have no counterpart in training patches where CMB enters only as a minor perturbation atop dust emission.

Figures~\ref{fig:simreal}(g) and~(h) confirm that reconstruction performance follows the exact same boundary. Dust-dominated tiles above $300\,\mu$K$_{\rm CMB}$ show consistent positive gain in both $\eta$ and $\beta(5')$. Both metrics rise monotonically with local \planck{} dust rms and $2'$ non-Gaussian wavelet kurtosis while showing weak dependence on this distance within the dust-dominated class. On CMB- or noise-dominated tiles below $300\,\mu$K$_{\rm CMB}$, coherent beam-scale transfer vanishes and $\eta$ falls well below unity because independent Gaussian background modes carry no cross-scale phase coupling.

\subsection{Relation to other generative approaches}
\label{sec:discussion_related}

ForSE \citep{2021ApJ...911...42K} and FORSE+ \citep{2024A&A...686A.290Y} address all-sky dust foreground realization for CMB polarization rather than localized sky reconstruction. Because archival \planck{} GNILC polarization maps resolve $12'$ over only ${\sim}9\%$ of the sky, ForSE maps $80'$ Stokes $Q$ and $U$ fields to $12'$ using adversarial discriminators trained against $12'$ total-intensity patches, and FORSE+ extends this to $3'$ under scale-invariance assumptions. Although each step reduces nominal pixel size by $6.7\times$, \citet{2021ApJ...911...42K} emphasize that their networks aim to reproduce statistical foreground properties rather than the true small-scale morphology of the observed sky. Nominal pixel SR factors therefore cannot be compared without cross-spectral verification. Our \planck{}-to-ACT task spans a $5\times$ nominal beam ratio from $5'$ to $1'$, yet the component coherent with ACT narrows the effective beam by $2.0\times$ from $5\farcm50$ to $2\farcm81$ and carries no measurable phase coherence below ${\sim}2'$ (Section~\ref{sec:results_posterior}). Evaluating both Minkowski functionals, which improve on I100 and Spider-1 but not on ACT (Section~\ref{sec:results_nongauss}), and cross-spectral $\beta(k)$ separates statistical realism from true sky recovery. We have not run ForSE or FORSE+ on our intensity benchmarks and make no claim regarding their phase coherence.

Relative to prior astrophysical diffusion and GAN studies (Section~\ref{sec:intro}), our work introduces an observation-anchored Schr\"{o}dinger bridge trained solely on multi-physics simulations and calibrated turbulence fields. We combine this model with scale-resolved reproducibility checks, compact-source cross-matches and multi-draw reliability flags against ACT and submillimeter catalogs, and cross-instrument transfer, while showing that draw-to-draw spread does not calibrate total posterior uncertainty. Unpaired cycle-consistent architectures \citep[e.g.,][]{2026A&C....5501070P} could train directly on unaligned sky surveys to narrow the simulation-to-real gap of Section~\ref{sec:discussion_simreal}. However, unpaired losses enforce marginal distribution matching rather than pixel-level phase fidelity, and matched-frequency real pairs remain needed as held-out evaluation benchmarks. Combining synthetic pretraining with held-out real-pair fine-tuning is a natural direction for future work.

\subsection{Limitations}
\label{sec:discussion_limits}

Our evaluations establish six practical boundaries on the use of \astrodsb{}. First, coherent SR gain occurs only on dust-dominated sky above $300\,\mu$K$_{\rm CMB}$ at 217\,GHz, covering $8.9\%$ of the \textsc{HEALPix} sky, and vanishes on CMB- or noise-dominated background sky (Section~\ref{sec:discussion_simreal}). Second, coherent transfer degrades steadily as input white noise increases (Section~\ref{sec:discussion_noise}). Third, on ACT no coherent gain survives below ${\sim}2'$, input resampling dominates systematic spread between $5'$ and $60'$, and ensemble variance does not provide a calibrated error bar (Sections~\ref{sec:results_posterior} and~\ref{sec:results_reproducibility}). Fourth, below its effective resolution the network produces heavier wavelet kurtosis tails than the sky, creating spurious fine-scale peaks on noise-free simulations, and does not improve excursion-set Minkowski functionals on ACT (Sections~\ref{sec:results_nongauss} and~\ref{sec:results_sources}). Fifth, $5.9\%$ of single-draw $5\sigma$ compact-source detections on ACT, or $5.1\%$ in the 12-draw mean, lack ACT or \planck{} counterparts. Bright isolated point sources that dominate their $256\times256$\,px tile also lose up to $43\%$ of their flux to the $2.5\times$ normalization ceiling (Section~\ref{sec:results_sources}), which requires retraining with wider headroom to remove. Sixth, the U-Net imprints a weak $2.98$\,px horizontal ripple carrying $0.1\%$--$0.4\%$ of the map rms, which we remove from all released FITS products with a narrow Fourier notch filter (Appendix~\ref{app:stripe}).

\section{Released all-sky reconstructions}
\label{sec:release}

\subsection{217\,GHz}
\label{sec:release217}

Beyond the ACT validation region of Section~\ref{sec:data_test_act}, we apply our trained model to the entire \planck{} 217\,GHz sky and release two full-sky reconstructions that include application of the ripple filter of Appendix~\ref{app:stripe}.
The first map sits on the $0\farcm5$ equatorial CAR pixelization. Section~\ref{sec:results_act} validates the reconstruction on the ACT validation region. %
Section~\ref{sec:discussion_simreal} motivates releasing a validity mask, selecting regions where the local $90'$ \planck{} rms exceeds $300\,\mu$K$_{\rm CMB}$. By solid angle, this mask covers $14.4\%$ of the ACT validation split and $8.4\%$ of the CAR sky.  Because CAR pixels subtend $0\farcm5\cos\delta$ in right ascension, the network sees high-declination sky stretched horizontally by $1/\cos\delta$, which makes the CAR reconstruction anisotropic at $|\delta|\gtrsim30\degr$ and suppresses its $5'$--$16'$ power at $|\delta|\gtrsim50\degr$.

Therefore we also release a second map that is an all-sky reconstruction on a \textsc{HEALPix} grid at $N_{\rm side}=8192$ with ${\approx}0\farcm43$ pixel spacing \citep{2005ApJ...622..759G}. We predict this map across $37{,}632$ overlapping $256\times256$\,px gnomonic (local TAN) tiles with square $0\farcm5$ pixels centered on $N_{\rm side}=56$ pixels, oriented equatorial north up, and Hann-blend them onto the sphere.  Comparing both full-sky reconstructions across $1{,}301$ dust-dominated $2\fdg13$ tiles spanning all declinations validates the \textsc{HEALPix} product against the CAR product.  Across the $397$ ACT-overlap tiles, most of which lie near the equator at $|\delta| < 30\degr$, the two products agree in coherence with ACT within $0.01$ at every scale. Toward high declinations, however, the $1/\cos\delta$ horizontal stretch of CAR pixels makes CAR small-scale power strongly anisotropic between right ascension and declination and suppresses its mutual $8'$--$5'$ coherence with \textsc{HEALPix}. By contrast, the \textsc{HEALPix} reconstruction stays isotropic across the sphere within $4\%$ and cuts $>8'$ squared residuals against \planck{} above $|\delta| = 50\degr$ by more than half, making it our recommended product outside equatorial fields.
The validity mask for the \textsc{HEALPix} product covers $8.9\%$ of the sky. 

Both maps, their validity masks, and local rms maps are archived on Zenodo (\citealt{Xu2026AstroDSBdata}, \dataset[doi:10.5281/zenodo.24337658]{https://doi.org/10.5281/zenodo.24337658}).

\subsection{857\,GHz}
\label{sec:release857}

Similarly, we apply our trained model to the entire \planck{} 857\,GHz sky on the $N_{\rm side}=8192$ \textsc{HEALPix} grid using the same $0\farcm5$ tiling as at 217\,GHz. As at 217\,GHz, the input is the 2013 nominal-mission map with zodiacal emission removed, rather than the 2018 map tested in Section~\ref{sec:results_herschel}. Using the cross-spectral Gaussian beam fit of Section~\ref{sec:results_posterior} against the \herschel{} 350\,\micron{} map of Spider-1, this full-sky reconstruction sharpens the coherent effective beam by a factor of $1.42$, from $4\farcm24$ to $2\farcm99$. Because thermal dust emission rises toward submillimeter frequencies as $\nu^{\beta_{\mathrm{dust}}} B_\nu(T_{\mathrm{dust}})$, the \planck{} 857\,GHz map has a much higher dust SNR and supports reliable SR over a substantially larger fraction of the sky.

To determine where coherent sharpening holds in fainter cirrus, we scaled down the Spider-1 \planck{} 857\,GHz map, added each scaled copy to three faint high-latitude \planck{} fields, and compared the reconstructions against the equally scaled \herschel{} 350\,\micron{} map. Across all three backgrounds, the coherent effective beam sharpens by a factor of at least $1.34$ at a median local $90'$ rms of $0.90$\,MJy\,sr$^{-1}$ and at least $1.24$ at $0.42$\,MJy\,sr$^{-1}$, whereas the gain drops to $1.10$ or less at $0.24$\,MJy\,sr$^{-1}$. We therefore adopt a local $90'$ \planck{} rms cutoff of $0.42$\,MJy\,sr$^{-1}$ for the 857\,GHz validity mask, covering $48.8\%$ of the sky.

Because \herschel{} Hi-GAL observed at 350\,\micron{}, the wavelength of \planck{} 857\,GHz, we also test compact-source recovery across the ACT validation field using the $5\sigma$ pipeline of Table~\ref{tab:sources}. Within $1\farcm5$, our 857\,GHz reconstruction increases recovery of Hi-GAL 350\,\micron{} catalog sources \citep{2016A&A...591A.149M} by nearly $60\%$ over the \planck{} input, from $525$ to $826$ sources, while raising chance-corrected footprint precision $P_{\rm corr}$ from $60\%$ to $66\%$. Recovery of Hi-GAL dust clumps \citep{2021MNRAS.504.2742E} rises similarly from $407$ to $658$ of the $7{,}638$ sources as $P_{\rm corr}$ improves from $53\%$ to $59\%$. This precision gain does not extend to the brightest $5\%$ of 350\,\micron{} sources, although their completeness still rises. Against the $1{,}032$ \planck{} PCCS2E 857\,GHz sources \citep{2016A&A...594A..26P} within $3\farcm0$, completeness rises from $40\%$ to $56\%$ while $P_{\rm corr}$ decreases from $61\%$ to $55\%$, reflecting the $5'$ \planck{} beam limit of PCCS2E as at 217\,GHz.

This map, its validity mask, and local rms map are also archived on Zenodo (\citealt{Xu2026AstroDSBdataV3}, \dataset[doi:10.5281/zenodo.25363521]{https://doi.org/10.5281/zenodo.25363521}).

\subsection{Related products}
\label{sec:releaserelated}

Because of potential interest, we also apply our SR model to the entire \planck{} sky at the intermediate frequencies 353\,GHz and 545\,GHz. Their provisional validity masks select local $90'$ \planck{} rms levels above $910\,\mu$K$_{\rm CMB}$ at 353\,GHz and $0.22$\,MJy\,sr$^{-1}$ at 545\,GHz, covering $16.1\%$ and $38.0\%$ of the sky, respectively. We set each threshold where the fraction of input tiles covered by our training distribution matches its value at the 217\,GHz cutoff (Section~\ref{sec:discussion_simreal}). These masks nest cleanly by dust brightness. The 217\,GHz mask lies inside the 353\,GHz mask, which lies inside the 545\,GHz mask, and all three lie inside the validated 857\,GHz mask of Section~\ref{sec:release857}. Because we have not repeated the Spider-1 dimming test at 353 or 545\,GHz, we treat both masks as provisional, noting that outside its mask the 353\,GHz map can convert input noise into spurious point-like peaks. As initial checks against \herschel{} 500\,\micron{}, which lies close to the 545\,GHz band, our 545\,GHz reconstruction sharpens the fitted coherent beam on Spider-1 by a factor of $1.24$. Across the ACT field, it also increases $5\sigma$ recovery of Hi-GAL 500\,\micron{} sources within $1\farcm5$ from $468$ in the \planck{} input to $756$ while raising $P_{\rm corr}$ from $66\%$ to $72\%$.

\herschel{} has mapped selected regions at higher resolution across five bands at $70$, $160$, $250$, $350$, and $500\,\micron$. In particular, Hi-GAL covers the full $360\degr$ of Galactic longitude within $|b| < 1\degr$ \citep{2016A&A...591A.149M, 2020MNRAS.492.5420S}, the \herschel{} Gould Belt Survey (HGBS) images nearby molecular clouds \citep{2010A&A...518L.102A}, and the \herschel{} imaging survey of OB Young Stellar objects (HOBYS) targets high-mass star-forming complexes \citep{2010A&A...518L..77M}. Because most of the sky inside our validity masks lies outside these targeted footprints, our all-sky SR maps should be of interest where finer structure matters.

The \planck{} 353, 545, and 857\,GHz maps have been combined with \textit{IRAS} 100\,\micron{} in modified-blackbody fits to derive all-sky maps of 353\,GHz dust optical depth $\tau_{\mathrm{dust}}$ and dust temperature $T_{\mathrm{dust}}$ \citep[e.g.,][]{2014A&A...571A..11P}. Reconstructing the individual frequency maps first and repeating those modified-blackbody fits with propagated uncertainties lies beyond the scope of this work. As a practical approximation, we instead applied our SR model directly to the published parameter maps. For $\tau_{\mathrm{dust}}$, the provisional validity mask, where the local $90'$ rms exceeds $6.5\times10^{-6}$, covers $14.9\%$ of the sky, nearly all of it inside the 353\,GHz mask. Within this mask the $\tau_{\mathrm{dust}}$ reconstruction shows the effects of SR, which ought to be of some guidance. The mask includes the HGBS clouds, where the local $\tau_{\mathrm{dust}}$ rms around the dense cores spans roughly $2$ to $60$ times the cutoff. In contrast, the faint Spider-1 field of Section~\ref{sec:results_herschel} has a median local $\tau_{\mathrm{dust}}$ rms of only $1.4\times10^{-6}$. Spider-1 therefore lies mostly inside the 857\,GHz mask but entirely outside the 353\,GHz and $\tau_{\mathrm{dust}}$ masks, and so neither of those two reconstructions can be tested on Spider-1.

Like the parent intensity maps, $\tau_{\mathrm{dust}}$ spans a wide dynamic range, whereas $T_{\mathrm{dust}}$ is much flatter, though full of interesting morphology related to dense structure. Across the regions we inspected, applying our model to $T_{\mathrm{dust}}$ sharpens scan stripes near the Galactic Center and smooths small-scale noise in Spider-1 rather than recovering finer structure, and so we do not release a $T_{\mathrm{dust}}$ reconstruction. The 353\,GHz, 545\,GHz, and $\tau_{\mathrm{dust}}$ maps, together with their provisional validity masks and local rms maps, are archived on Zenodo alongside the 857\,GHz product.

Higher-resolution \herschel{}-derived column-density and temperature maps are available for Hi-GAL \citep{2020MNRAS.492.5420S} and, through the \herschel{} Optimized Tau and Temperature (HOTT) products, for the HGBS clouds \citep{2022ApJ...941..135S}, but these surveys likewise cover only a small fraction of our valid sky. Because the HGBS clouds lie inside the $\tau_{\mathrm{dust}}$ mask, however, the HOTT maps allow us to test our $\tau_{\mathrm{dust}}$ reconstruction directly. We scaled the 1\,THz HOTT optical-depth maps to 353\,GHz using their companion \planck{} spectral-index maps and selected the 21 fields that contain a fully mapped square at least $1\degr$ across. Using the cross-spectral beam fit of Section~\ref{sec:release857}, our reconstruction sharpens the coherent effective beam across these 21 fields from a median $5\farcm21$ to $2\farcm95$. The per-field sharpening factor has a median of $1.77$ and reaches at least $1.5$ in 20 of the 21 fields.

\section{Conclusions}
\label{sec:conclusions}

We developed \astrodsb{}, a generative SR model based on the Diffusion Schr\"{o}dinger Bridge that reconstructs sub-beam emission starting directly from an observed low-resolution survey map. We trained our model exclusively on synthetic dust continuum and multi-band radiative-transfer images from \textsc{Starforge} magnetohydrodynamic molecular-cloud simulations supplemented by calibrated turbulence fields, using no real-sky observations.

\begin{enumerate}

\item We tested generalization on unseen molecular-cloud simulations exposed to an interstellar radiation field $100\times$ stronger than in any training run. Our model recovered a median $70\%$ of the beam-suppressed small-scale power with strong positional accuracy at the input beam scale, showing that turbulent dust priors learned under solar-neighborhood conditions transfer across extreme radiation environments.

\item Applied to \planck{} 217\,GHz observations near the Galactic Center and evaluated against Atacama Cosmology Telescope 220\,GHz maps, our model sharpened the coherent effective beam from $5\farcm50$ to $2\farcm81$ while preserving diffuse large-scale emission and avoiding ground-based scan stripes. However, phase-coherent recovery declined rapidly on finer angular scales and vanished well above the ground-based resolution limit.

\item In compact-source extraction across the Galactic Center test region, our model outperformed both the original \planck{} map and classical maximum-correlation deconvolution. At fixed high catalog purity, it recovered $76\%$ more real compact sources than \planck{} and $24\%$ more than classical deconvolution, while roughly doubling the recovery of cataloged dust clumps, resolving close sub-beam pairs, and conserving wide-aperture source flux.

\item Across all three Galactic dust benchmarks, our reconstructions reproduced multiscale filamentary skewness and kurtosis much more accurately than the low-resolution inputs and far outperformed phase-randomized controls sharing the same power spectrum. This confirms that the diffusion bridge restores coherent cross-scale filamentary structure rather than merely boosting small-scale variance. However, excursion-set boundary geometry did not improve on the ground-based millimeter field, and the network generated heavier fine-scale wavelet tails below its reconstructed beam.

\item Without retraining, our model transferred across space observatories from \planck{} 857\,GHz to \herschel{} 350\,\micron{} in Spider-1, sharpening the effective resolution by about a factor of two and doubling compact-source completeness. Applied across wavelength regimes from \hst{} to \jwst{} near-infrared imaging of M83, it achieved partial small-scale sharpening and higher source recovery despite stellar emission and filter differences.

\item Controlled white-noise injection experiments showed that coherent beam-scale recovery degrades smoothly rather than abruptly as input noise increases. Filamentary sharpening persisted under moderate pixel noise even after broadband high-frequency noise reduced full-band correlation summaries, before falling to the input noise floor once per-pixel signal-to-noise ratios dropped to two or below.

\item Comparing our synthetic training set directly against real sky regions showed that coherent SR holds only on dust-dominated sky exceeding a local \planck{} 217\,GHz fluctuation level of $300\,\mu$K$_{\rm CMB}$. That regime covers $8.9\%$ of our released all-sky \textsc{HEALPix} map, whereas fainter background-dominated sky falls outside the training distribution and should be masked out in small-scale analyses. In addition, repeated sampling from our single trained network underpredicts total sub-beam uncertainty, a small fraction of detected compact peaks remain unconfirmed, and bright isolated point sources saturate the adaptive normalization ceiling. Retraining with wider normalization headroom, broader low-intensity background priors, and independent model ensembles or held-out survey fine-tuning provides a direct path to relaxing these boundaries.

\item Because thermal dust emission is much brighter at submillimeter frequencies than at 217\,GHz, we also release an all-sky \planck{} 857\,GHz reconstruction. Validation tests on dimmed Spider-1 observations support its use across $48.8\%$ of the sky, expanding the valid area severalfold over our 217\,GHz map. We accompany it with all-sky 353\,GHz, 545\,GHz, and dust optical-depth reconstructions carrying provisional validity masks nested inside the 857\,GHz mask. Tested against \herschel{}-derived optical-depth maps across Gould Belt clouds, the dust optical-depth reconstruction sharpens the coherent effective beam by a median factor of $1.77$.

\end{enumerate}

\begin{acknowledgments}
D.X. acknowledges the support of the Natural Sciences and Engineering Research Council of Canada (NSERC), funding reference number 568580. D.X. also acknowledges support from the Eric and Wendy Schmidt AI in Science Postdoctoral Fellowship Program, a program of Schmidt Sciences. J.S.S. is supported by NSERC Discovery Grant RGPIN-2023-04849 and a University of Toronto Connaught New Researcher Award. Y.Z. acknowledges the support of the State funding managed by the French National Research Agency (ANR) under the France 2030 program, reference ANR-23-IACL-0005, as well as the ``MiMoGC'' JCJC grant (ANR-26-CE23-7469). The Dunlap Institute is funded through an endowment established by the David Dunlap family and the University of Toronto. Computations were performed on the Trillium supercomputer at the SciNet HPC Consortium. SciNet is funded by Innovation, Science and Economic Development Canada; the Digital Research Alliance of Canada; the Ontario Research Fund: Research Excellence; and the University of Toronto.

The Astro-DSB framework on which this work builds is publicly available at \url{https://github.com/L-YeZhu/AstroDSB} \citep{Zhu2025AstroDSB}. Our SR code and configuration files are publicly available on GitHub at \url{https://github.com/xuduo117/AstroDSB_SupRes} and archived on Zenodo as release v1.0.0 (\citealt{Xu2026AstroDSBcode}, \dataset[doi:10.5281/zenodo.24014987]{https://doi.org/10.5281/zenodo.24014987}). Our trained model weights at epoch~9101, reproduction scripts for all figures and tables, and released sky products are archived on Zenodo (\citealt{Xu2026AstroDSBdata}, \dataset[doi:10.5281/zenodo.24337658]{https://doi.org/10.5281/zenodo.24337658}). Those sky products comprise the stripe-filtered \astrodsb{} reconstructions of \planck{} 217\,GHz on the full-sky \textsc{HEALPix} $N_{\rm side}=8192$ grid and the equatorial CAR grid across both the full sky and the ACT validation region, accompanied by their $300\,\mu$K$_{\rm CMB}$ validity masks and local rms maps, together with the Spider-1 and registered M83 reconstructions. Version~3 of this record (\citealt{Xu2026AstroDSBdataV3}, \dataset[doi:10.5281/zenodo.25363521]{https://doi.org/10.5281/zenodo.25363521}) adds our 857\,GHz, 545\,GHz, 353\,GHz, and $\tau_{\mathrm{dust}}$ reconstructions of Sections~\ref{sec:release857} and~\ref{sec:releaserelated} with their validity masks and local rms maps, together with PNG previews of every map and mask. The \hst{} and \jwst{} observations of M83 were obtained from the Mikulski Archive for Space Telescopes (MAST) at the Space Telescope Science Institute and can be accessed via \dataset[doi:10.17909/bmvy-yy28]{https://doi.org/10.17909/bmvy-yy28}. STScI is operated by the Association of Universities for Research in Astronomy, Inc., under NASA contract NAS5--26555.
\end{acknowledgments}

\software{Astro-DSB SR code \citep{Xu2026AstroDSBcode}, astropy, astroquery, healpy, matplotlib, numpy, PyTorch, reproject, scikit-image, scipy, TurbuStat \citep{2019AJ....158....1K}}

\appendix
\section{Model and Training Configuration}
\label{app:config}

In this appendix, we list the complete network, optimization, data-preparation, normalization, and prediction hyperparameters used across all \astrodsb{} experiments in Tables~\ref{tab:arch_config} and~\ref{tab:train_config}.

\begin{table}[ht]
\centering
\caption{Network architecture hyperparameters.}
\label{tab:arch_config}
{\footnotesize
\begin{tabular}{lll}
\hline\hline
Parameter & Value & Description \\
\hline
\multicolumn{3}{l}{U-Net backbone} \\
Base channel width       & 128                  & $C_{\rm base}$ \\
Channel multiplier       & $[1,1,2,2,4,4]$      & Per-scale width factors \\
Residual blocks per scale & 2                   & \\
Attention resolutions    & $32, 16, 8$\,px      & Self-attention scales \\
Dropout                  & 0.1                  & \\
Timestep conditioning    & Sinusoidal + AdaGN   & Scale-shift normalization \\
Input channels           & 2                    & $[\mathbf{x}_t;\,\mathbf{y}]$ \\
Output channels          & 1                    & $f_\theta$ prediction \\
Total weights            & 125{,}388{,}186      & Trainable \\
\hline
\multicolumn{3}{l}{Projection head} \\
Layer 1                  & Conv($1{\to}2$, $3{\times}3$, pad 1) & \\
Activation               & SiLU                 & \\
Layer 2                  & Conv($2{\to}1$, $1{\times}1$)        & \\
Output activation        & Sigmoid              & Maps to $[0,1]$ \\
\hline
\multicolumn{3}{l}{DSB bridge} \\
Diffusion steps $T$      & 1000                 & \\
$\xi_{\max}$             & 0.02                 & Linear noise schedule \\
M1 noise level $\lambda$  & 0 (not used)  & Bridge starts at $\mathbf{y}$ \\
EMA decay                & 0.999                & I100 and ensemble weights \\
\hline
\end{tabular}}
\end{table}

\begin{table}[ht]
\centering
\setlength{\tabcolsep}{3.0pt}
\caption{Training and data configuration hyperparameters.}
\label{tab:train_config}
{\footnotesize\renewcommand{\arraystretch}{0.86}
\begin{tabular}{lll}
\hline\hline
Parameter & Value & Description \\
\hline
\multicolumn{3}{l}{Optimization} \\
Optimizer                & AdamW \citep{2017arXiv171105101L} & \\
Learning rate            & $10^{-4}$, cosine    & $6.7\to4.1\times10^{-5}$ in final stage \\
Gradient clip            & $\|\nabla\|_2 = 1.0$ & \\
Precision                & bfloat16             & Mixed precision \\
Epochs             & 9101           & $4102+2000+3000$, Section~\ref{sec:methods_training} \\
Batch size               & 2 items/GPU          & 16 patches/GPU after flattening \\
Effective patch batch    & 64                   & Across $4\times$ H100 GPUs \\
Wall time          & $\approx4 + 1.2 + 1.4$\,days & 4$\times$ NVIDIA H100 80\,GB \\
\hline
\multicolumn{3}{l}{Training data (rate among eligible patches and realized fraction)} \\
Clean continuum (mod.\ BB) & 50\% of items   & Section~\ref{sec:data_synth} \\
\textsc{SKIRT} multi-band  & 50\% of items   & Section~\ref{sec:data_skirt} \\
Turbulence generator & 0.35 (35\%)     & Replaces crop in 65\% of draws \\
Target patch size        & $256\times256$\,px   & \\
Synthetic crop range     & 512--1536\,px        & Working grid $\le768^2$\,px \\
Patches per training item & 8                  & \\
Patches per validation item & 4               & \\
Output pixel scale       & 0.5\,arcmin\,px$^{-1}$ & Reference scale \\
HR (ACT-like) beam       & 0.4--3.5\,px FWHM    & 0.3--1.6\,px for turbulence fields \\
LR (Planck-like) beam    & 3--6$\times$ HR beam & Downsample to $51\times51$ \\
\hline
\multicolumn{3}{l}{Sky components (input and target, Section~\ref{sec:data_pipeline})} \\
Galactic cirrus          & 0.75 (73\%)    & Fractal, $P(k)\propto k^{-2.7}$ \\
Magnetic striations      & 0.5 (48\%)     & Anisotropic fibers \\
CMB GRF                  & 0.9 (77\%)     & 1--5\% of signal, non-clean \\
CIB confusion field      & 0.95 (96\%)    & $10^{4}$--$3\times10^{4}$ sources \\
Bright point sources     & 43\% of continuum & Clean continuum only \\
Vacuum / attenuated / clumps & 3.3\% / 6.5\% / 16.6\% & Non-turbulence patches \\
\hline
\multicolumn{3}{l}{Instrumental noise (input only on $51\times51$ grid, Section~\ref{sec:data_pipeline})} \\
Regimes            & clean 15\%, low 21\%, ord.\ 64\% & \\
Gaussian white noise     & 2--24\% of $\sigma_c$ & 0.1--2.4\% low, 0--2\% clean \\
Signal-correlated shot noise & 0.5 (42.5\%) & Outside clean regime \\
Correlated (red) noise & 0.5 (42.5\%) & 20--60\% var., $1+(\ell_{\rm knee}/\ell)^3$ \\
Scanning stripes ($1/f$) & 0.5 (42.5\%)   & rms 0.1--0.3\,$\sigma_c$ (0.005--0.03 low) \\
Upsampling         & bicubic 2/3, bilinear 1/3 & Validation uses bicubic \\
Post-interp.\ HF noise   & 1--3\% of $\sigma$   & Anti-kernel-learning \\
Sub-pixel shift    & 0.5            & $\pm0.5$\,px, input only \\
Flips and rotation & 0.5 each, 0.5  & Rotation $0\degr$--$360\degr$, median pad \\
\hline
\multicolumn{3}{l}{Normalization} \\
Transition scale $\alpha$ & $3\,\sigma_x$       & Adaptive per patch \\
SR headroom factor       & 2.5                  & $p_{\max}/p_{\min}$ multiplier \\
Percentile clip          & 0.1th / 99.9th       & Smart Bounds \\
$\sigma$ cap             & $\pm 10\,\sigma_x$   & Smart Bounds \\
Target clipping    & $[0,1]$        & Input-derived bounds \\
\hline
\multicolumn{3}{l}{Map prediction} \\
Reverse bridge steps     & 20 / 100       & Maps / I100 and ensemble \\
Sliding-window stride    & 128\,px        & \\
Edge padding             & Reflection           & Trimmed post-blend \\
Blending                 & 2D Hann window       & \\
Stripe filter      & Released maps  & Appendix~\ref{app:stripe} \\
\hline
\end{tabular}}
\end{table}

\section{$\Delta$-variance}
\label{app:dvar}
\label{sec:metric_dvar}

\begin{figure*}
  \centering
  \includegraphics[width=\textwidth]{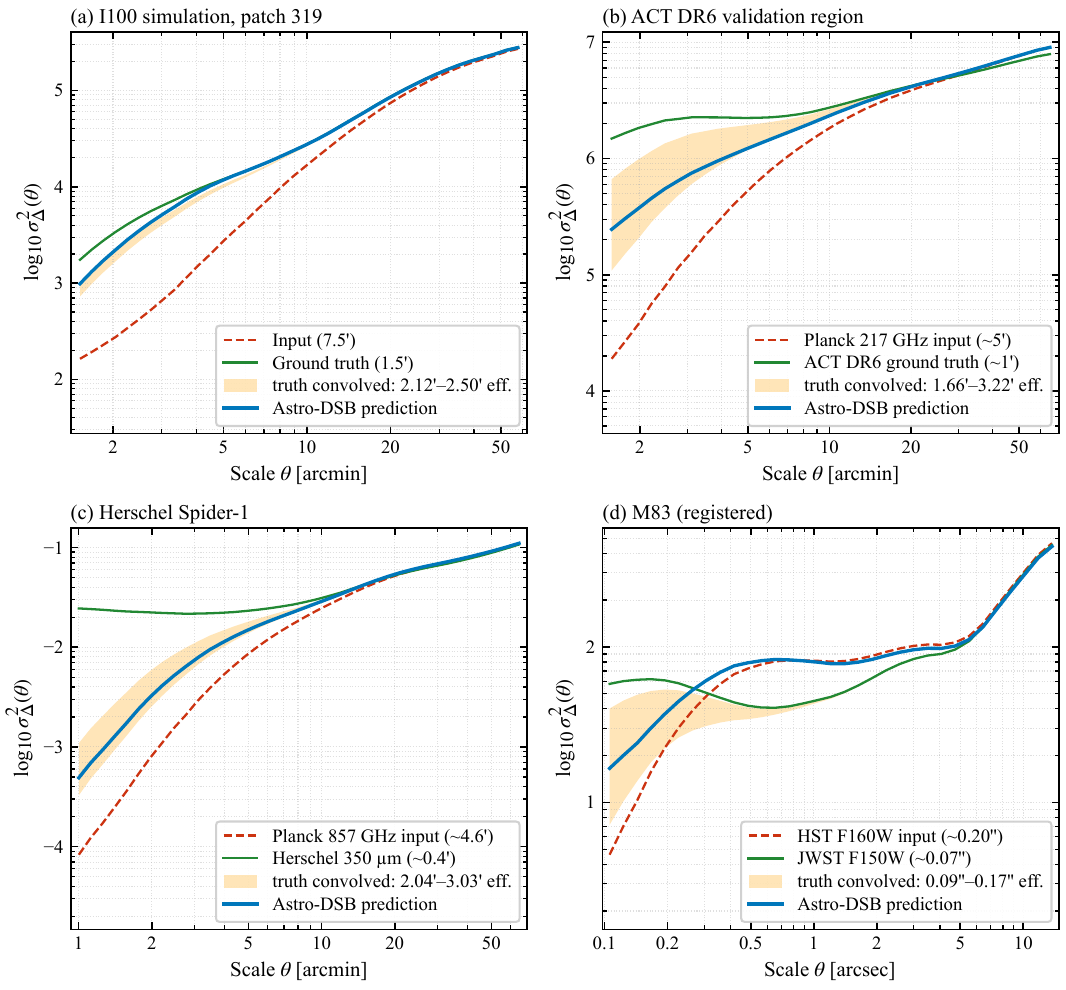}
  \caption{$\Delta$-variance spectra of the input (red dashed), reference truth (green), and \astrodsb{} prediction (blue) for (a) the I100 patch of Figure~\ref{fig:i100}, (b) the ACT validation region, (c) Spider-1, and (d) registered M83, with orange bands showing the reference truth convolved to the effective-resolution bounds listed in each legend. See Appendix~\ref{app:dvar}.}
  \label{fig:dvar}
\end{figure*}

In this appendix, we present the real-space $\Delta$-variance formulation and spectra across our four benchmarks. The $\Delta$-variance \citep{1998A&A...336..697S, 2008A&A...485..917O} measures the variance of a map convolved at angular lag $\theta$ with a zero-mean compensated filter $\odot_\theta$,
\begin{equation}
  \sigma^2_\Delta(\theta) =
    \left\langle \left[ I * \odot_\theta \right]^2 \right\rangle.
  \label{eq:delta_var}
\end{equation}
Here $\odot_\theta$ consists of a Gaussian core and a negative annulus of diameter ratio $1.5$. We evaluate Equation~\ref{eq:delta_var} with \textsc{TurbuStat} \citep{2019AJ....158....1K}, which implements the mask-weighted estimator of \citet{2008A&A...485..917O}. Although $\sigma^2_\Delta(\theta)$ integrates the same two-point information as $P(k)$ on an infinite unmasked plane, its real-space mask weighting handles irregular survey footprints without boundary apodization. It also links directly to standard molecular-cloud turbulence studies and brackets the reconstructed resolution on ACT more tightly than $P(k)$ alone (Section~\ref{sec:results_act}). Figure~\ref{fig:dvar} shows $\sigma^2_\Delta(\theta)$ across all four benchmarks alongside reference bands computed with the kernels of Section~\ref{sec:metric_pk}.

\section{Periodic network ripple}
\label{app:stripe}

\begin{figure*}
  \centering
  \includegraphics[width=\textwidth]{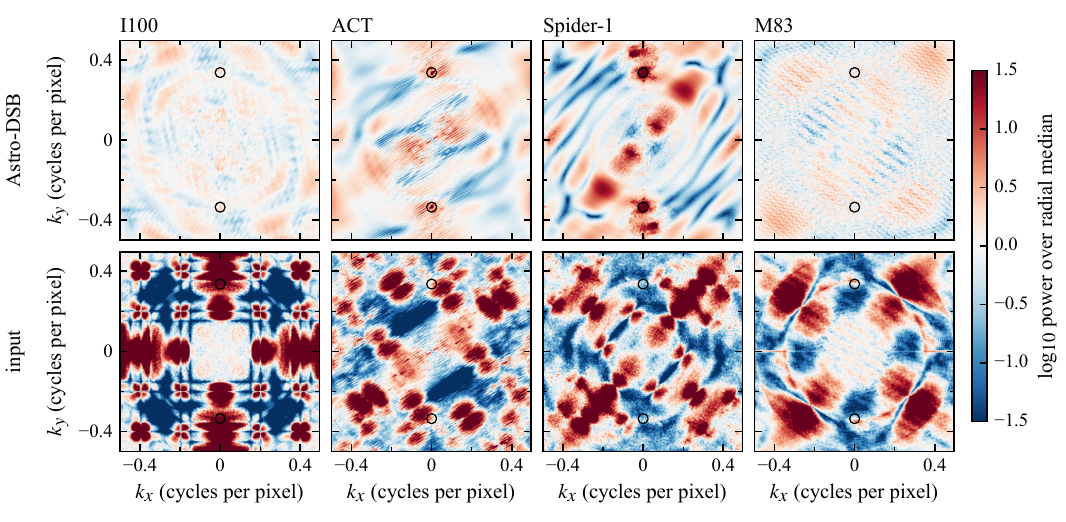}
  \caption{Two-dimensional power spectra divided by their azimuthal median for \astrodsb{} predictions (top row) and low-resolution inputs (bottom row) across I100 (stacked over the 320 validation slots), ACT, Spider-1, and M83. Circles mark $(k_x, k_y) = (0, \pm0.336)$\,cycles\,px$^{-1}$, while lower-row patterns arise from coarse-grid resampling. See Appendix~\ref{app:stripe}.}
  \label{fig:stripe}
\end{figure*}

In this appendix, we examine the weak periodic horizontal ripple produced by our trained U-Net and verify its internal origin. Figure~\ref{fig:stripe} displays two-dimensional power spectra divided by their azimuthal median for the predictions and inputs of our four benchmarks. The U-Net output exhibits a pair of narrow peaks at $(k_x, k_y) = (0, \pm0.336)$\,cycles\,px$^{-1}$ on ACT and Spider-1, more weakly on I100, and not detectably on M83. This wavenumber corresponds to a horizontal ripple of period $2.98$\,px fixed to network pixel coordinates, producing the narrow spike near $1\farcm5$ in Figure~\ref{fig:i100}(d) across most held-out I100 patches.

Three tests confirm that the network itself generates this ripple rather than sky features, tiling, or input interpolation. First, production training targets show no excess at these wavenumbers, whereas single-tile $256\times256$\,px I100 predictions exhibit the spike without Hann blending. Second, rotating an ACT input crop by $90\degr$ before prediction keeps the spike locked to the network's internal $k_y$ axis, and so rotating the output back moves the ripple onto the sky's $k_x$ axis. Third, the lattice patterns in the bottom row of Figure~\ref{fig:stripe} arise from resampling coarse grids onto network pixels, reflecting the $51\times51$ training grid in I100, tilted \textsc{HEALPix} pixels in ACT and Spider-1, and rotated \hst{} pixels in M83. Passing held-out I100 skies through nearest-neighbor, bilinear, bicubic, B-spline, and grid-free Fourier resampling yields the same $k_y$-only peak at $0.336$\,cycles\,px$^{-1}$ for every kernel. Grid-free Fourier resampling eliminates coarse-grid aliasing yet leaves the spike unchanged. In all released FITS maps, we remove this ripple with a narrow Fourier notch filter. Within $\pm0.02$\,cycles\,px$^{-1}$ of each spike, every Fourier amplitude is scaled down so that its power matches the median power of adjacent $k_y$ rows at the same $k_x$, while its phase is retained. Because the ripple carries only $0.1\%$--$0.4\%$ of the map rms at wavenumbers where $C(k) \approx 0$, this filter alters every two-point, higher-order, and compact-source metric in this paper by less than $10^{-3}$.

\section{Representative median I100 patch}
\label{app:median}

\begin{figure*}
  \centering
  \includegraphics[width=\textwidth]{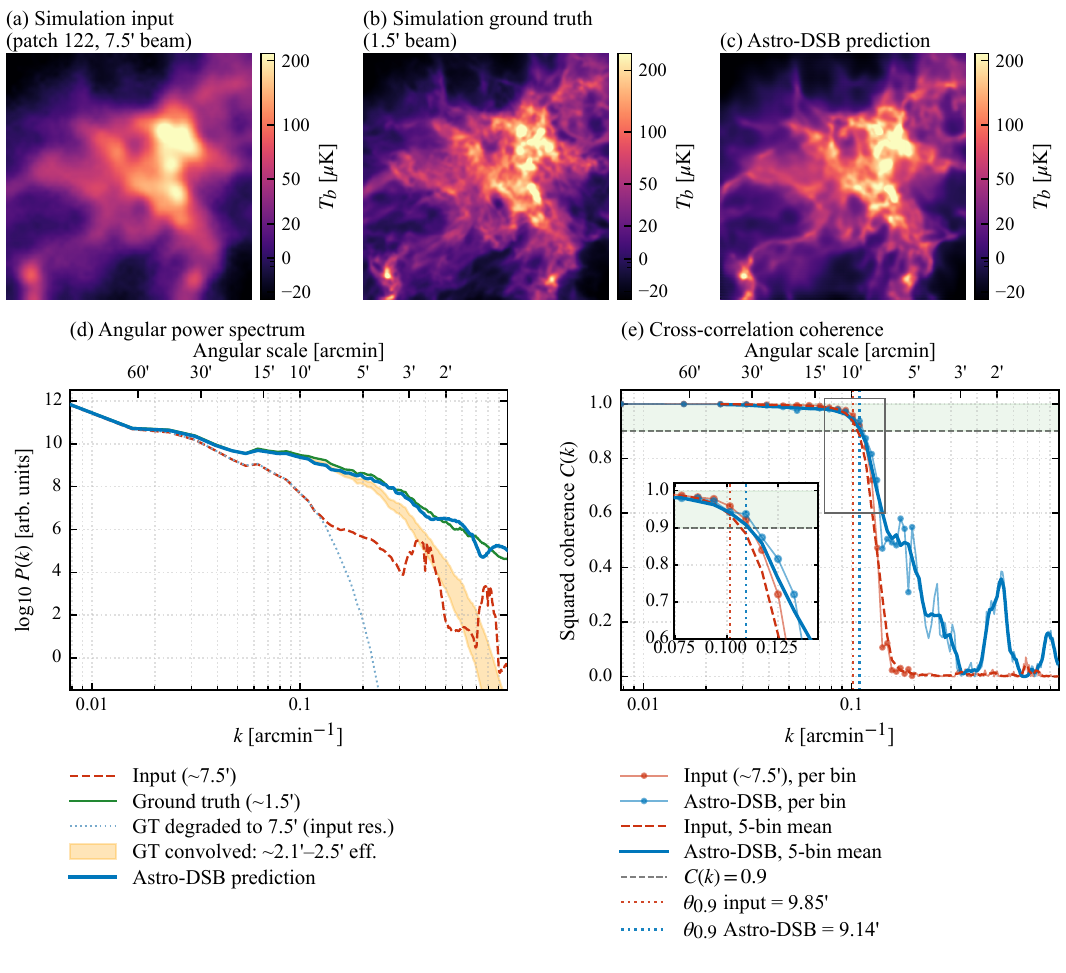}
  \caption{Same as Figure~\ref{fig:i100}, but for the held-out I100 patch closest to the joint population median across our four two-point figures of merit. 
  }
  \label{fig:median}
\end{figure*}

In this appendix, we present a representative held-out I100 simulation patch because the illustrative patch of Figure~\ref{fig:i100} sits in the lower decile of $\beta(7\farcm5)$. Figure~\ref{fig:median} displays the held-out I100 patch closest to the joint population median across $\eta$, $F$, $f_\theta$, and $\beta(7\farcm5)$. On this patch, each of the four two-point metrics sits near the 50th percentile of the 266 patches in Table~\ref{tab:fom_i100}, with $\beta(7\farcm5) = 0.64$ and $F = 0.70$. Unlike Figure~\ref{fig:i100}(d), panel (d) of Figure~\ref{fig:median} shows no spike near $1\farcm5$, and neither figure is notch-filtered. The network ripple of Appendix~\ref{app:stripe} varies between patches, exceeding $0.3$\,dex of excess power over adjacent wavenumbers in $29\%$ of the 266 patches and staying below $0.1$\,dex in $54\%$. Between $1\farcm5$ and $1\farcm2$ this patch instead carries less fine-scale power than the truth, below the $1\farcm5$ truth beam where we make no claim. Note that our ACT, Spider-1, and M83 benchmarks each consist of a single contiguous sky field, rather than patches, displayed in full in Figures~\ref{fig:comprehensive}--\ref{fig:m83}.

\bibliography{astro_dsb_refs,revision_refs}{}
\bibliographystyle{aasjournalv7}

\end{CJK*}

\end{document}